\documentclass[twocolumn,amsmath]{aastex702}
\usepackage{enumitem, amsmath, bm, lipsum, caption, multirow, subfig, soul, cancel}
\usepackage{newunicodechar}
\newunicodechar{−}{-}
\usepackage{xcolor}
\setlist[itemize]{noitemsep, topsep=0pt}
\setlist[enumerate]{noitemsep, topsep=0pt}

\newcommand{\todo}{\ifmmode \text{\color{purple}\Huge{\(\bullet\)}} \else {\color{purple}{\Huge$\bullet$}}\fi}
\newcommand{\finish}{\ifmmode \text{\color{blue}\Huge{\(\bullet\)}} \else {\color{blue}{\Huge$\bullet$}}\fi}

\usepackage{xcolor}

\definecolor{revisionorange}{HTML}{e76a00}

\newcommand{\minr}[1]{\textcolor{red}{#1}}
\newcommand{\grar}[1]{\textbf{\textcolor{revisionorange}{#1}}}

\newcommand{\nclump}{15210 }
\newcommand{\nclumpy}{9763 }
\newcommand{\nnonclumpy}{24669 }
\newcommand{\ntotal}{34432 }

\begin{document}

\title{The Evolving Origin of Star-forming Clumps at $2<z<12$: Observational Constraints on Mergers and VDI with JWST/NIRCam Legacy Fields}

\author[0009-0005-1487-7772]{Ryo Albert Sutanto}
\affiliation{Astronomical Institute, Tohoku University, 6-3 Aramaki, Aoba-ku, Sendai 980-8578, Japan}
\email{}

\author[0000-0002-5956-8018]{Itsna Khoirul Fitriana}
\email{}
\affiliation{Astronomy Research Group, Institut Teknologi Bandung, Jl. Ganesha No. 10 Bandung 40132, Indonesia}
\affiliation{National Astronomical Observatory of Japan, 2-21-1, Osawa, Mitaka, Tokyo 181-8588, Japan}
\affiliation{Bosscha Observatory, Institut Teknologi Bandung, Jl. Peneropongan Bintang, Lembang, Bandung Barat 40391, Indonesia}
\email{}

\author[0000-0002-6386-5373]{Lucky Puspitarini}
\affiliation{Astronomy Research Group, Institut Teknologi Bandung, Jl. Ganesha No. 10 Bandung 40132, Indonesia}
\affiliation{Bosscha Observatory, Institut Teknologi Bandung, Jl. Peneropongan Bintang, Lembang, Bandung Barat 40391, Indonesia}
\email{}

\author[0000-0002-5258-8761]{Abdurro'uf}
\affiliation{Department of Astronomy, Indiana University, 727 East Third Street, Bloomington, IN 47405, USA}
\email{fnuabdur@iu.edu}

\author[0000-0001-6102-9526]{Irham Taufik Andika}
\affiliation{Technical University of Munich, TUM School of Natural Sciences, Department of Physics, James-Franck-Str. 1, D-85748 Garching,
Germany}
\affiliation{Max-Planck-Institut für Astrophysik, Karl-Schwarzschild-Str. 1, D-85748 Garching, Germany}
\email{}

\author[0009-0006-8034-6061]{Muhammad Nur Ihsan Effendi}
\affiliation{Astronomy Graduate Program, Institut Teknologi Bandung, Jl. Ganesha 10, Bandung 40132, Indonesia}
\email{}

\author[0009-0009-3404-5673]{Novan Saputra Haryana}
\affiliation{Astronomical Institute, Tohoku University, 6-3 Aramaki, Aoba-ku, Sendai 980-8578, Japan}
\email{}

\author[0000-0002-5897-2158]{Ibnu Nurul Huda}
\affiliation{Research Center for Computation, National Research and Innovation Agency, Jl. Sangkuriang No. 10, 40135 Bandung, Indonesia}
\email{}

\author[0000-0001-6282-5778]{Anton Timur Jaelani}
\affiliation{Astronomy Research Group, Institut Teknologi Bandung, Jl. Ganesha No. 10 Bandung 40132, Indonesia}
\affiliation{Bosscha Observatory, Institut Teknologi Bandung, Jl. Peneropongan Bintang, Lembang, Bandung Barat 40391, Indonesia}
\email{}

\author[0009-0008-0862-8966]{Sultan Hadi Kusuma}
\affiliation{Astronomy Graduate Program, Institut Teknologi Bandung, Jl. Ganesha 10, Bandung 40132, Indonesia}
\email{}

\author[0000-0002-4752-128X]{Dian P. Triani}
\affiliation{Center for Astrophysics, Harvard and Smithsonian, 60 Garden St, Cambridge, MA 02138, USA}
\email{}

\author[0000-0003-1551-519X]{Hesti Retno Tri Wulandari}
\affiliation{Astronomy Research Group, Institut Teknologi Bandung, Jl. Ganesha No. 10 Bandung 40132, Indonesia}
\affiliation{Bosscha Observatory, Institut Teknologi Bandung, Jl. Peneropongan Bintang, Lembang, Bandung Barat 40391, Indonesia}
\email{}

\author[0000-0001-7205-9472]{Mochamad Ikbal Arifyanto}
\affiliation{Astronomy Research Group, Institut Teknologi Bandung, Jl. Ganesha No. 10 Bandung 40132, Indonesia}
\email{}
\affiliation{Bosscha Observatory, Institut Teknologi Bandung, Jl. Peneropongan Bintang, Lembang, Bandung Barat 40391, Indonesia}
\email{}

\author[0000-0001-8549-1811]{Hakim Luthfi Malasan}
\affiliation{Astronomy Research Group, Institut Teknologi Bandung, Jl. Ganesha No. 10 Bandung 40132, Indonesia}
\email{}
\affiliation{Bosscha Observatory, Institut Teknologi Bandung, Jl. Peneropongan Bintang, Lembang, Bandung Barat 40391, Indonesia}
\email{}
\author[]{Yayan Sugianto}
\affiliation{Astronomy Research Group, Institut Teknologi Bandung, Jl. Ganesha No. 10 Bandung 40132, Indonesia}
\email{}
\affiliation{Bosscha Observatory, Institut Teknologi Bandung, Jl. Peneropongan Bintang, Lembang, Bandung Barat 40391, Indonesia}
\email{}

\author[]{Endang Soegiartini}
\affiliation{Astronomy Research Group, Institut Teknologi Bandung, Jl. Ganesha No. 10 Bandung 40132, Indonesia}
\email{}
\affiliation{Bosscha Observatory, Institut Teknologi Bandung, Jl. Peneropongan Bintang, Lembang, Bandung Barat 40391, Indonesia}
\email{}



\begin{abstract}
We investigate the demographics and formation mechanisms of clumpy galaxies at $2<z<12$. Using JWST/NIRCam imaging across $\sim800$ arcmin$^2$ from five legacy fields (CEERS, GOODS-N, GOODS-S, PRIMER-UDS, and PRIMER-COSMOS), we identify rest-frame UV sub-kiloparsec clumps, yielding \nclumpy clumpy galaxies from \ntotal galaxies. The clumpy fraction peaks at $\sim55\%$ during cosmic noon ($2<z<3$), declines toward earlier epochs, and generally increases with stellar mass. Clumpy galaxies tend to be more massive, with higher star formation rates (SFRs) and broader dust attenuation distributions. After matching in stellar mass and redshift, low-clump galaxies exhibit small SFR and specific SFR (sSFR) offsets ($\sim0.1$ dex) relative to non-clumpy controls, while high-clump galaxies exhibit larger positive offsets where well constrained. The clumpy fraction increases with projected overdensity at $2<z<6$, even after accounting for stellar mass, sSFR, and redshift. We investigate clump origins using radial age gradients, clump-to-host stellar mass ratios, and merger-rate comparisons. Our results suggest a possible shift from a larger merger contribution at $z \gtrsim 6$ toward greater in-situ disk fragmentation near cosmic noon. This interpretation is supported by the declining fraction of hosts with clumps above the adopted Toomre mass threshold toward lower redshifts and by inferred rates generally exceeding predicted major-plus-minor merger rates near cosmic noon. More frequent negative radial age gradients in massive hosts and their excess over predicted merger rates at $4.5 < z < 6$ suggest that this shift may occur earlier in more massive galaxies, although its timing remains uncertain.
\end{abstract}




\section{Introduction} \label{sec:intro}
Deep imaging surveys with the Hubble Space Telescope (HST) have revealed that star-forming galaxies at high redshift are morphologically irregular, frequently hosting giant, UV-bright star-forming clumps \citep{abraham1996morphologies, elmegreen2004chain, conselice2004observing, elmegreen2009bulge, elmegreen2009clumpy, forster2011constraints, wuyts2013candels, guo2015clumpy, guo2018clumpy, zanella2019clumps,sattari2023fraction, kalita2024rest}. These kpc-scale structures are massive ($\gtrsim 10^7 M_\odot$) and act as major sites of star formation, contributing $10$--$50\%$ of the host galaxy's total star formation rate (SFR) near the peak of cosmic star-formation activity at $z\sim 2$ \citep{guo2015clumpy, shibuya2016clumpy, zanella2019clumps, sattari2023fraction, claeyssens2025clump, sok2025stellar}. \added{Rather than reflecting irregular morphological features, clumpy structures may provide important insights into the physical processes governing early galaxy assembly.}

The physical origin of these clumps remains a central question in galaxy evolution. \added{Two primary formation mechanisms have been proposed: \textit{in-situ} formation \citep[e.g.,][]{noguchi1999clumpy, bournaud2007rapid, dekel2009formation, ceverino2010clumpy, cacciato2012evolution}, and \textit{ex-situ} formation \citep[e.g.,][]{matteo2008starburst, mandelker2014population}.} \textit{In-situ} clumps form via violent disk instability (VDI) in gas-rich, turbulent disks. This formation pathway is quantified by the Toomre instability parameter $Q$ \citep{toomre1964gravitational}, which depends on the velocity dispersion $\sigma$ and surface density $\Sigma$ of the gas disk. Regions with $Q < 1$ are gravitationally unstable, allowing gravitational collapse and subsequent clump formation. This process is sustained by cold gas accreted along cosmic web filaments \citep{dekel2009formation}, which maintain the disk at high gas fraction and high surface density. \added{Ex-situ clumps may originate as accreted satellites or merging companions that formed outside the host galaxy.} \added{Galaxy mergers may also induce gravitational instabilities and gas compression within the host, triggering the formation of new in-situ clumps.} \added{Therefore, merger-driven clump formation is not necessarily equivalent to ex-situ formation.}

Previous HST-era studies largely favored the \textit{in-situ} formation of clumps through violent disk instability (VDI) around the cosmic noon epoch, supported by the observed peak in the clumpy fraction ($f_{\rm clumpy} \sim 60\%$) at $z\sim2$ \citep{shibuya2016clumpy, sattari2023fraction}. This interpretation was motivated by the similarity between the redshift evolution of the clumpy fraction and the cosmic star formation rate density \citep[CSFRD,][]{madau2014cosmic}, as well as by kinematic signatures consistent with rotating disk galaxies \citep{wuyts2013candels, genzel2008bulge}.

\added{The advent of the James Webb Space Telescope (JWST) has substantially improved our ability to investigate clumpy galaxies across cosmic time.} \added{Its Near-Infrared Camera (NIRCam) provides the sensitivity and spatial resolution necessary to identify lower-contrast, sub-kiloparsec clumps that were previously difficult to detect with HST, extending rest-frame UV clump studies to $z\sim10$ \citep[e.g.,][]{claeyssens2025clump}.} \added{Recent JWST observations have revealed that clumps at $z\sim6$--$8$ can contribute up to $\sim76\%$ of their host galaxies' rest-frame UV light \citep{de2025fraction}, while some clumps also correspond to genuine stellar-mass overdensities rather than merely UV-bright regions \citep{kalita2025near}.} \added{These findings provide new opportunities to investigate the physical nature and formation mechanisms of clumps in the early universe.}

\added{Nevertheless, the dominant mechanisms responsible for clump formation remain debated, particularly at higher redshifts ($z>3$).} \added{\citet{ribeiro2017vimos} proposed that multiple formation channels may coexist at $2\lesssim z\lesssim6$, with massive clumps preferentially originating from mergers and lower-mass clumps forming through VDI.} \added{More recently, JWST-based studies have suggested an increasingly important role for merger-driven clump formation at $z>6$ \citep{nakazato2024merger, harikane25uvlf}, challenging the conventional picture of predominantly \textit{in-situ} clump formation.} \added{Distinguishing between these formation pathways is essential for understanding the subsequent evolution of clumps, including whether they migrate inward and contribute to bulge growth \citep{mandelker2014population} or are disrupted by stellar feedback before reaching the galactic center \citep{hopkins2012stellar}.}

Despite these advances, interpretation remains challenging due to heterogeneous selection criteria and/or small sample sizes. Furthermore, the rapidly increasing volume of JWST imaging makes traditional visual classification impractical. Motivated by the need for homogeneous measurements across wide redshift ranges, we present an automated framework for identifying clumpy galaxies from multi-band imaging data, aiming to use the latest JWST datasets to provide a more comprehensive and systematic study of clumpy galaxies. 

Throughout this paper, we adopt the standard flat $\Lambda$CDM cosmology with $\Omega_m=0.3$, $\Omega_\Lambda=0.7$, and $H_0=70\text{km s}^{-1} \text{Mpc}^{-1}$. Photometric measurements are reported in the AB magnitude system \citep{okegun1983reference}. The manuscript is organized as follows: In Section~\ref{sec:data}, we present the observational data and sample selection. Section~\ref{sec:detection} details our automated clump detection method and spectral energy distribution (SED) fitting. Section~\ref{sec:fraction} discusses clump demographics as a population, while Section~\ref{sec:properties} focuses on their physical properties. In Section~\ref{sec:formation}, we analyze the possible origins of clump formation across different redshift ranges. Final remarks and conclusions are presented in Section~\ref{sec:conclusion}.

\section{Data and Sample Selection} \label{sec:data}
\subsection{Survey Fields}
We utilize publicly available JWST/NIRCam datasets, obtained from the DAWN JWST Archive \citep[DJA, ][]{valentino2023atlas}. These datasets encompass observations from multiple fields and surveys, providing deep, multi-filter imaging across a wide range of wavelengths.

The first dataset originates from the Extended Groth Strip (EGS) field, observed by the Cosmic Early Evolution Release Survey \citep[CEERS, ERS-1345, PI: Finkelstein,][]{finkelstein2023ceers}. This program includes two epochs of NIRCam observations covering a total area of \minr{107.8} arcmin$^2$. Imaging is reaching a 5$\sigma$ depth of 28.6 mag in F444W.

The second dataset includes observations from the Great Observatories Origins Deep Survey (GOODS) fields in both hemispheres. The GOODS-North field combines data from several JWST surveys, including PANORAMIC \citep[GO-2514, PI: Williams,][]{williams2024panoramic}, JADES \citep[GTO-1181, PI: Eisenstein,][]{eisenstein2023jades}, and CONGRESS \citep[GO-3577, PI: Egami,][]{egami2023congress}, covering a total area of \minr{94.4} arcmin$^2$. GOODS-South combines observations from FRESCO \citep[GO-1895, PI: Oesch,][]{oesch2023fresco}, JEMS \citep[GO-1963, PI: Williams,][]{williams2023jems}, and JADES \citep[GTO-1180, PI: Eisenstein,][]{eisenstein2023jades}, spanning \minr{72.8} arcmin$^2$. Both GOODS fields include up to 14 broadband and medium-band filters ranging from F090W to F444W.

The final dataset is taken from the Public Release Imaging for Extragalactic Research (PRIMER) survey \citep{dunlop2021primer}, which covers the Ultra Deep Survey (UDS) and COSMOS fields. The UDS field is divided into northern and southern regions, while the COSMOS field is separated into eastern and western subfields. PRIMER shares common eight NIRCam filters ranging from F090W to F444W, reaching 5$\sigma$ depths of 27.9~mag in the UDS field and 28.0 mag in the COSMOS field. The survey spans \minr{293.5} arcmin$^2$ in UDS and \minr{208.8} arcmin$^2$ in COSMOS.

Together, these datasets offer extensive NIRCam imaging, enabling a comprehensive study of galaxy populations in the early universe. It is also complemented by spectroscopic redshift measurements from various previous surveys, including those utilizing JWST NIRSpec, providing a robust spectroscopic redshift constraint for a subset of galaxies. A summary of the survey fields is presented in Table~\ref{tab:field_description}.

\begin{deluxetable*}{l c c p{5cm} p{5cm}}
\tablecaption{Field Description \label{tab:field_description}}
\tablehead{
\colhead{Dataset} & 
\colhead{\parbox[c]{1.5cm}{\centering Area \\ (arcmin$^2$)}} & 
\colhead{\parbox[c][1.5cm][c]{1.5cm}{\centering F444W 5$\sigma$ \\ Depth (mag)}} &
\colhead{HST Filters} & 
\colhead{JWST Filters}}
\startdata 
CEERS           & 107.8     & 28.6  & F435W, F606W, F814W, F105W, F125W, F140W, F160W & F070W, F090W, F115W, F140M, F150W, F182M, F200W, F210M, F277W, F356W, F410M, F430M, F444W \\
\hline
GOODS-North     & 94.4      & 27.97 & F435W, F475W, F606W, F775W, F814W, F850LP, F850LPU, F105W, F110W, F125W, F140W, F160W & F090W, F115W, F150W, F182M, F200W, F210M, F277W, F335M, F356W, F410M, F444W\\
\hline
GOODS-South     & 72.8      & 28.20 & F435W, F606W, F775W, F814W, F850LP, F105W, F110W, F125W, F140W, F160W & F090W, F115W, F150W, F182M, F200W, F210M, F250M, F277W, F300M, F335M, F356W, F410M, F430M, F444W\\
\hline
PRIMER-UDS      & 293.5     & 27.9  & F435W, F606W, F606WU, F775W, F814W, F850LP, F105W, F125W, F140W, F160W & F090W, F115W, F140M, F150W, F200W, F277W, F356W, F410M, F430M, F444W\\
\hline
PRIMER-COSMOS   & 208.8     & 28.0  & F435W, F475W, F606W, F606WU, F814W, F850LP, F105W, F125W, F140W, F160W & F090W, F115W, F150W, F200W, F277W, F356W, F410M, F444W\\
\hline
Total           & 777.3     &   N/A    &       N/A      &  N/A\\
\enddata
\end{deluxetable*}

\subsection{Data}
We utilize imaging data reduced with the procedure described in \cite{valentino2023atlas}, which we briefly summarize here. The imaging data were extracted from level-2 products and processed using the \textsc{grizli} pipeline \citep{brammer2023grizli}. The images were drizzled to a pixel scale of $0.\!''04$ for all available filters. However, for GOODS field, images were drizzled to pixel scale of $0.\!''02$ in short-wavelength channel filter and $0.\!''04$ in long-wavelength channel filter. To ensure consistent pixel sampling throughout our analysis, we reproject the GOODS images with a pixel scale of $0.\!''02$ onto a common grid with pixel scale of $0.\!''04$. 

We also utilize the photometric catalog provided by the DJA, which provides photometric measurements of galaxies derived from source extraction methods, including aperture, isophotal, and corrected fluxes, as well as photometric quality flags. Source photometry was measured within a fixed aperture radius of $0.\!''5$. The measured fluxes were corrected to the auto flux in the detection band, scaled by $f_{auto, det}/f_{aper, det}$. 

\subsection{Photometric Redshift}
\begin{figure}
    \centering
    \includegraphics[width=\linewidth]{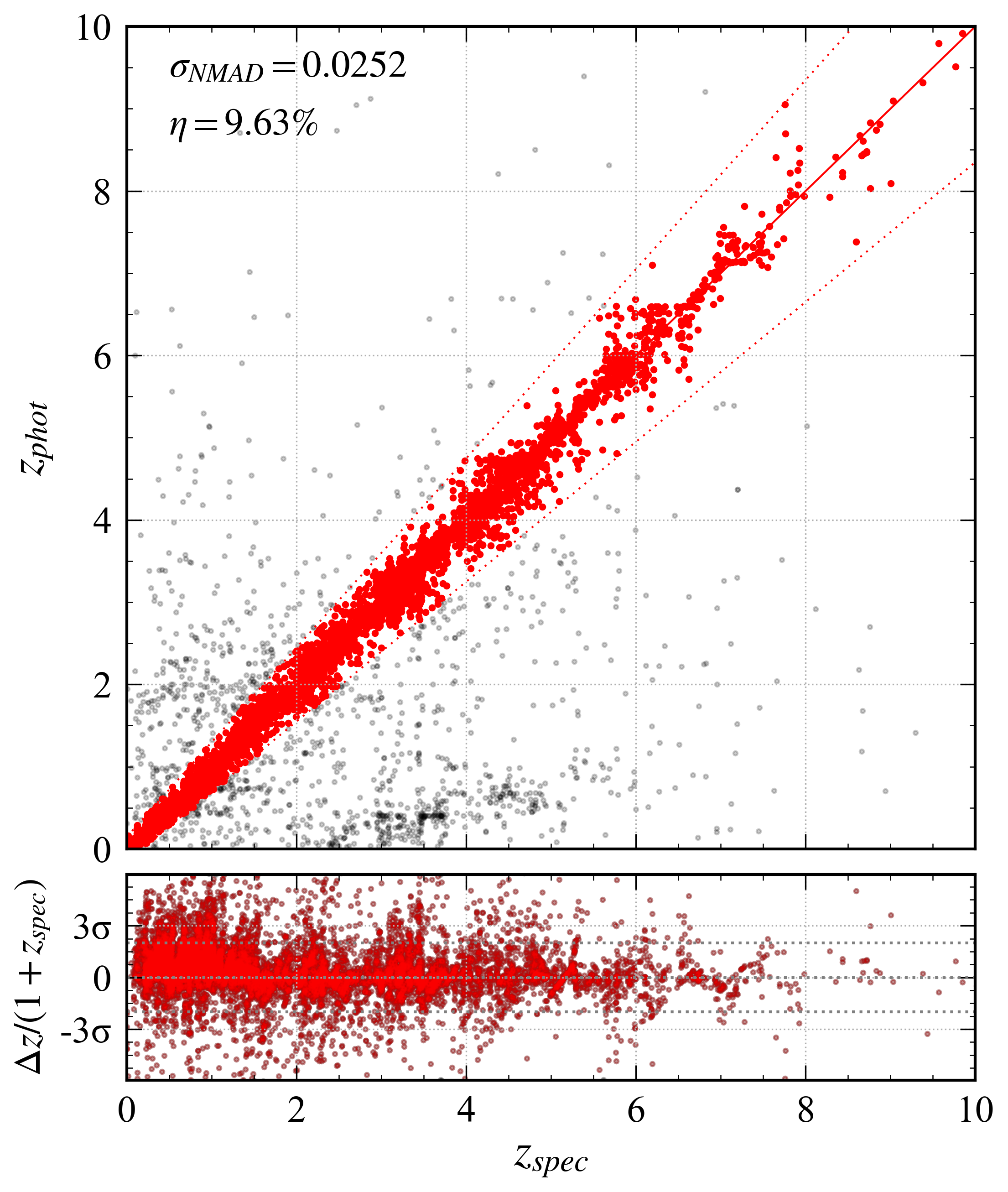}
    \caption{Comparison between spectroscopic redshift to our photometric redshift measurement derived from \textsc{eazy}. The red dotted lines indicate an outlier limit between spectroscopic redshift and photometric redshift, defined by $|\Delta z|/(1+z_{spec})=0.15$. Red data points represent galaxies with consistent spectroscopic and photometric redshift, while grey data point show outlier galaxies.}
    \label{fig:redshift}
\end{figure}

For our analysis, we require the full photometric redshift probability distribution function (PDF) information for each galaxy. Therefore, we rerun \textsc{eazy-py} \citep{brammer2008eazy} on each field using the available photometric catalogs to generate our own photo-$z$ catalogs, adopting the same template set used in the photometric redshift catalogs produced by DJA, i.e., \texttt{agn\_blue\_sfhz\_13}. This template set consists of 13 templates generated using Flexible Stellar Population Synthesis \citep[FSPS;][]{conroy2009propagation,conroy2010fsps}, together with a best-fit spectral template of an emission-line galaxy at $z=8.50$ \citep{carnall2023massive}, and a template designed to reproduce the spectrum of an obscured AGN torus source at $z=4.5$ \citep{kriek2013dust}. We also checked that this template set results in the lowest outlier percentage for this dataset, providing the best results for the catalog. We set the redshift range to $0<z<20$ using a redshift grid with a step size of $0.01(1+z)$ grid. We present the comparison between spectroscopic redshift from the DJA catalog to our photometric redshifts in Figure~\ref{fig:redshift}. We calculate the median absolute deviation of our photometric redshift measurement with
\begin{equation}
    \sigma_{\text{NMAD}} = 1.48\times\text{median}\left(\left|\frac{\Delta z-\text{median}(\Delta z)}{1+z_{spec}}\right|\right)
\end{equation}
with $\Delta z=z_{phot} -z_{spec}$. We obtain $\sigma_{\mathrm{NMAD}} = 0.025$, with an overall outlier fraction of \added{$\eta = 9.63\%$}, where outliers are defined as sources satisfying $|\Delta z|/(1+z_{\mathrm{spec}}) > 0.15$. Within the redshift range relevant to our analysis, the outlier fraction decreases to \added{$\eta = 4.51\%$}.

\added{Throughout the subsequent analysis, we adopt the spectroscopic redshift where a reliable measurement is available and the photometric redshift otherwise.}

\subsection{SED Fitting}\label{sec:sed}
We use CIGALE to estimate galaxy physical properties through a grid-based SED-fitting approach, obtaining likelihood-weighted parameter estimates and their associated uncertainties. We fixed the redshift of each galaxy to its derived photometric redshift from \textsc{eazy-py} or spectroscopic redshift if its available. 

We adopt a delayed-$\tau$ star formation history (SFH) model with an additional recent burst of star formation. The e-folding timescale ($\tau$) and the age ($t_0$) of the main stellar population is varied from 10 Myr to 3 Gyr. \added{The upper age limit is chosen to approximately correspond to the age of the Universe at the lowest redshift of our sample ($z=2$). For the recent burst component, we consider burst mass fractions of $f_{\rm burst} = [0, 0.01, 0.03, 0.1, 0.3]$, with burst ages ranging from 10 to 300 Myr and e-folding timescales ranging from 10 to 100 Myr.} We adopt the simple stellar population (SSP) models of \citet{bruzual2003stellar}, assuming a \citet{chabrier2003galactic} initial mass function (IMF). The stellar metallicity is allowed to vary from $Z = 0.0001$ to $0.05$.

We also include nebular emission templates with default configuration, which are based on \cite{inoue2011rest} generated with \textsc{cloudy} \citep{ferland1998cloudy, ferland2013cloudy}. We apply the dust attenuation model from \cite{calzetti2000dust} starburst attenuation curve, varying the nebular color excess of $E(B - V) = 0.0 - 1.5$ and a total-to-selective extinction ratio of $R_V = 4.05$. 

\subsection{Galaxy Sample} 

\begin{figure}
    \centering
    \includegraphics[width=\linewidth]{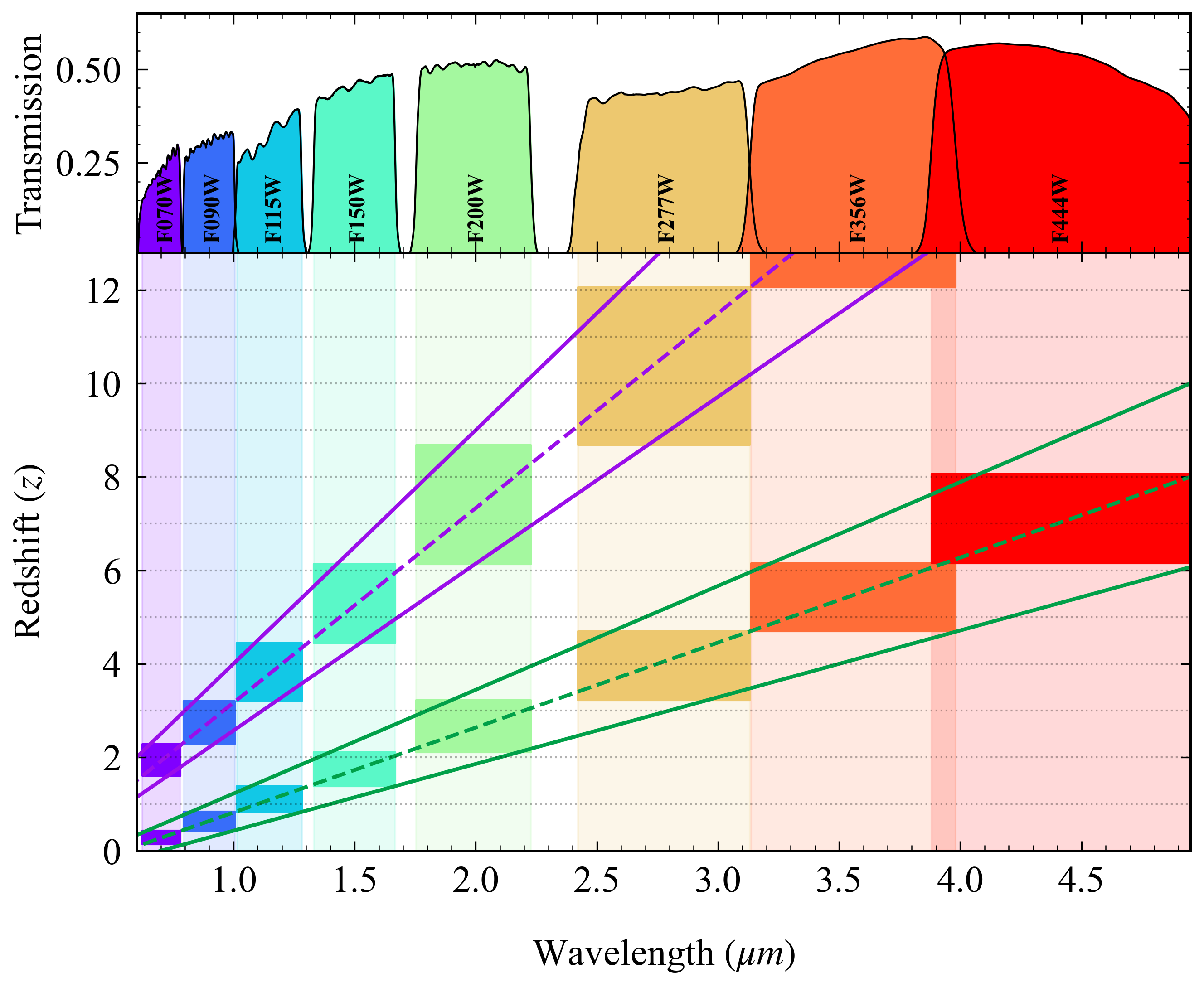}
    \caption{Filter--redshift mapping corresponds to rest-frame UV (2000--2800 \AA, purple line) and rest-frame optical (4000--7000 \AA, green line). \textit{Top panel}: Transmission curve of JWST NIRCam filters.}
    \label{fig:filter}
\end{figure}

Since our goal is to investigate the properties of star-forming clumps, we perform clump detection in the rest-frame UV, targeting wavelengths of $2000$--$2800$~\AA. We construct our galaxy sample over the redshift range of $2 < z < 12$. For each redshift interval, we select galaxies observed in the filter that best corresponds to this rest-frame wavelength range. The adopted filter--redshift mapping is shown in Figure~\ref{fig:filter}.

We summarize our galaxy sample selection criteria as follows:
\begin{enumerate}
    \item Flux radius $r > 0.\!''1$, where $r$ is defined as the radius enclosing 50\% of the total flux. This criterion excludes unresolved galaxies with sizes smaller than the measured point-spread function (PSF) in the F444W band and removes point-source objects.
    \item \added{AB magnitude at F444W, $m_{AB,~F444W}<28$, which close to the 5$\sigma$ depth of our shallowest fields. We adopt a common F444W magnitude limit of 28 mag to reduce differences in the parent sample selection among fields.}
    \item \added{Signal-to-noise ratio $S/N > 5$ in the observed filter corresponding to the rest-frame UV.}
    \item \added{We require \texttt{SExtractor} flags on rest-frame UV filter to be \texttt{FLAG} $< 8$, which exclude object with a bad source extraction, including truncation, saturation, or deblended image.}
    \item \added{Photometric redshift uncertainty $(z_{84}-z_{16}) / (1 + z) < 0.4$, with reduced chi-squared of fitting $\chi_{\nu}^2<5$}
    \item Stellar mass $M_* \ge 10^{8}~M_\odot$, \added{with reduced chi-squared of fitting $\chi_{\nu}^2<5$.}

\end{enumerate}
\added{Our final sample contains \ntotal galaxies with 2488 of them have their spectroscopic redshift measurement}. We summarize our galaxy sample in Table~\ref{tab:completeness}. 
 
\subsection{\added{Initial Setup}}

\added{We generate $3''\times3''$ (75 $\times$ 75 pixels) cutout images in all available filters for each galaxy in our sample. Since our analysis spans a wide redshift range, different observed filters are used to trace the rest-frame UV emission. To ensure consistent spatial resolution and reliable comparisons of clump photometry across filters, we perform PSF matching by convolving the images to the resolution of the filter with the broadest PSF: F444W for JWST.}

\added{The PSF reconstruction is performed independently for each filter in each field. We first identify point sources in each mosaic using the \texttt{MU\_MAX} and \texttt{MAG\_AUTO} measurements from \textsc{SExtractor} run on the detection band (F200W), selecting the line artifact in the \texttt{MU\_MAX}--\texttt{MAG\_AUTO} diagram, following \cite{genin2025dawn}. This selection is performed independently for each field. \textsc{SExtractor} is then rerun on each filter, and the resulting catalogs are cross-matched against the F200W point source catalog. \textsc{PSFEx} is subsequently run on each per-filter point source catalog to reconstruct the PSF.}

\added{For PSF matching, we convolve all filters to the resolution of F444W, which has the largest PSF FWHM in our filter set at $0\farcs16$. The convolution kernels are constructed using \textsc{pypher} \citep{boucaud2016}.}

\added{We also construct segmentation maps using the \texttt{galaxy\_region} function in \textsc{piXedfit} \citep{abdurrouf2021pixedfit}. This function combines segmentation maps generated independently in each available filter using \textsc{SEP} \citep{barbary2016sep}, a Python implementation of SExtractor \citep{bertin1996sextractor}. We adopt the following parameters for source detection and deblending: \texttt{DETECT\_THRESH} = 1.5, \texttt{DETECT\_MINAREA} = 10, \texttt{DEBLEND\_NTHRESH} = 32, and \texttt{DEBLEND\_MINCONT} = 0.005.}

\added{Our analysis, including clump identification and morphological parameter measurements depends on the adopted segmentation map, In the conventional straightforward source-detection methods, some galaxies may produce contaminated segmentation maps, caused by extended light profiles of bright neighboring galaxies, blending with foreground stars or neighboring galaxies, and instrumental artifacts. }

\added{To mitigate this issue, we adopt a multiband consensus procedure to construct the final galaxy segmentation map. Specifically, we generate individual segmentation maps using all available JWST filters and convert each map into a binary mask, where pixels identified as belonging to the galaxy are assigned a value of 1, and all other pixels are assigned 0. We then calculate the number of filters in which each pixel is identified as part of the galaxy. Pixels supported by at least half plus one of the available filters are retained to construct a consensus segmentation map. Finally, we identify the connected component containing the galaxy's catalog position and adopt it as the final galaxy segmentation region}.

\added{Using the resulting segmentation map and detection image, we determine the center of each galaxy with its flux-weighted centroid.}

\section{Identification of Clumpy Galaxies} \label{sec:detection}

\subsection{Identification of Clump Candidates} 

\begin{figure*}
        \subfloat{%
            \includegraphics[width=.48\linewidth]{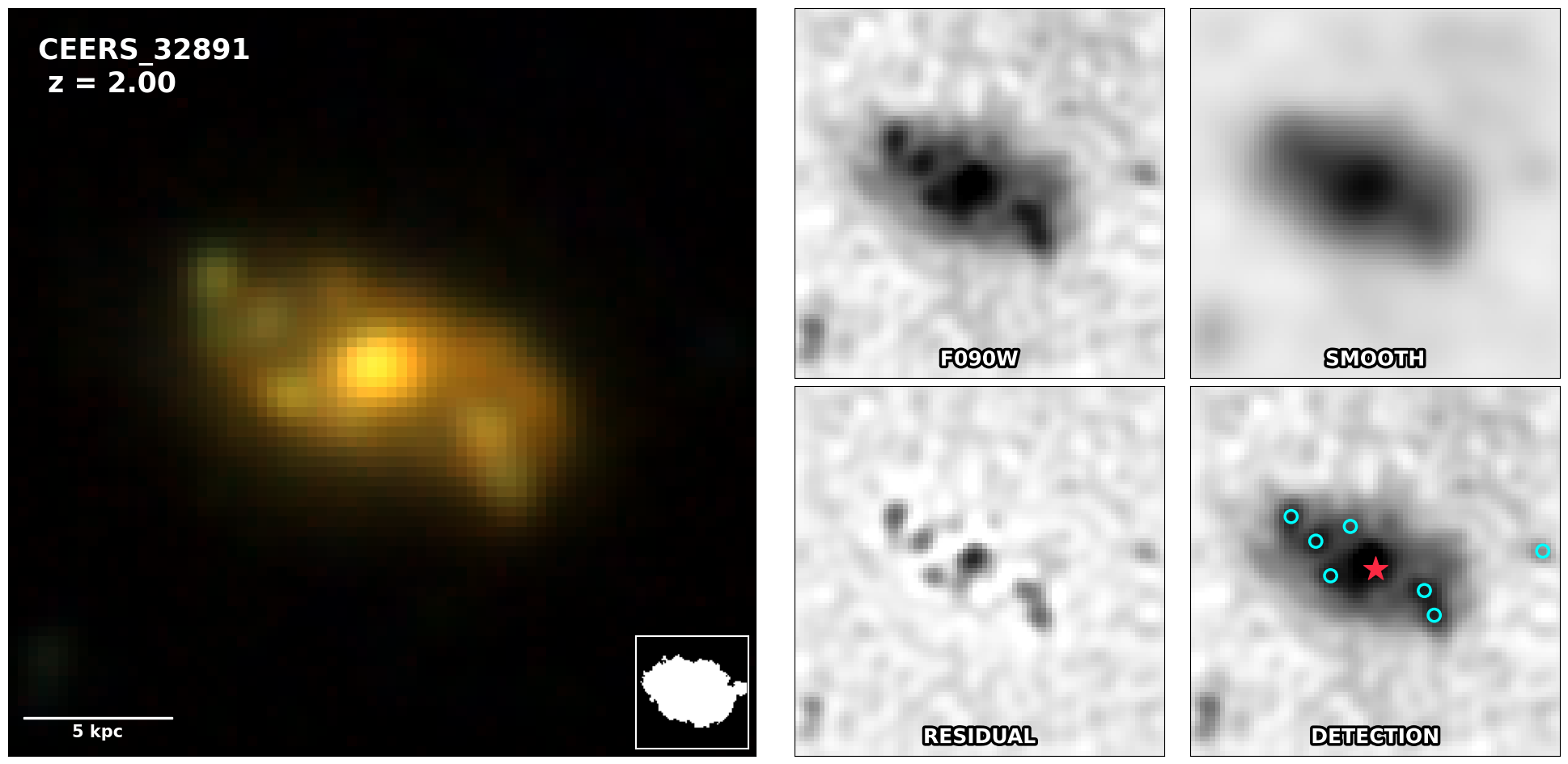}%
            \label{subfig:a}%
        }\hfill
        \subfloat{%
            \includegraphics[width=.48\linewidth]{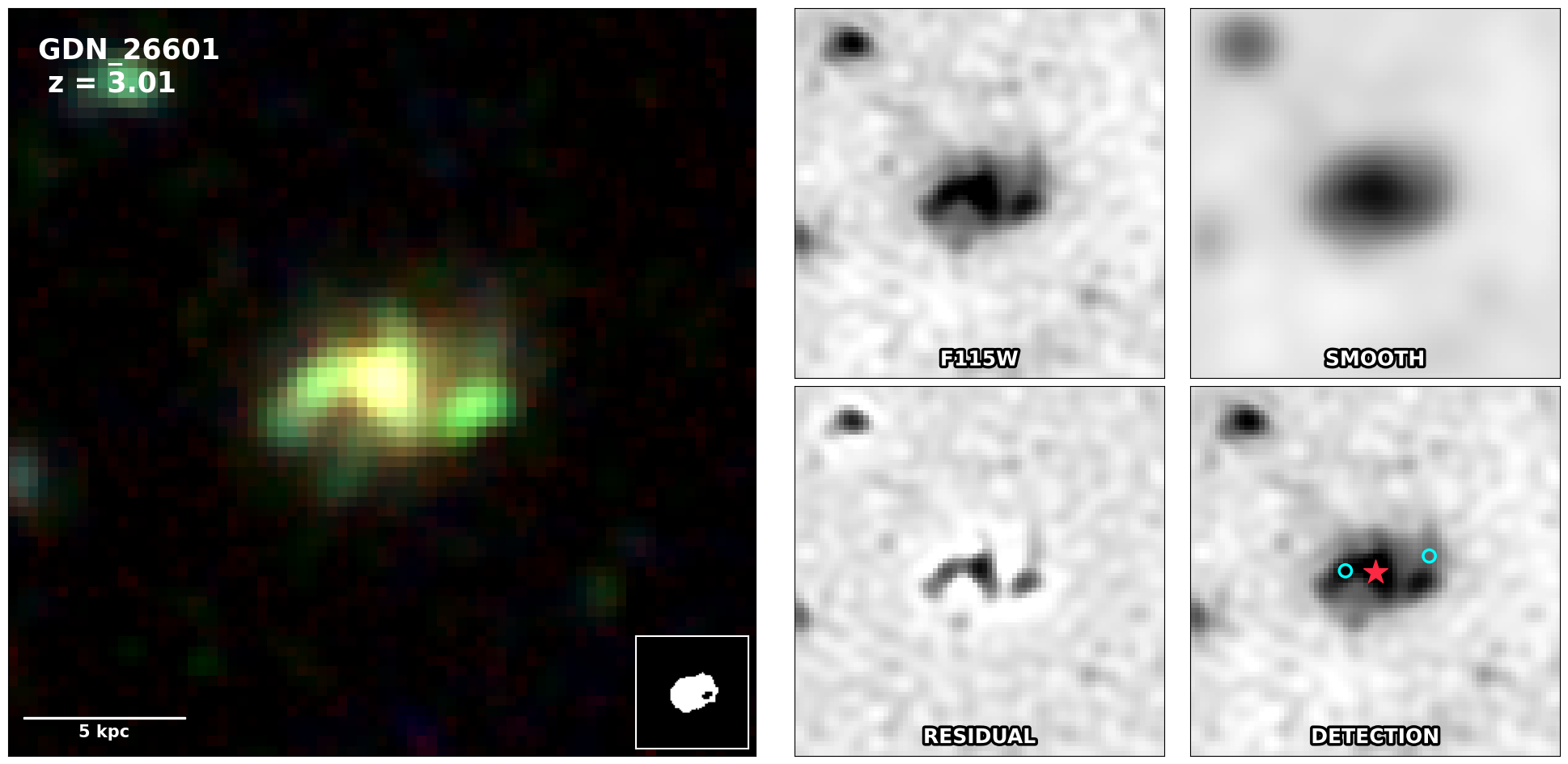}%
            \label{subfig:b}%
        }\\
        \subfloat{%
            \includegraphics[width=.48\linewidth]{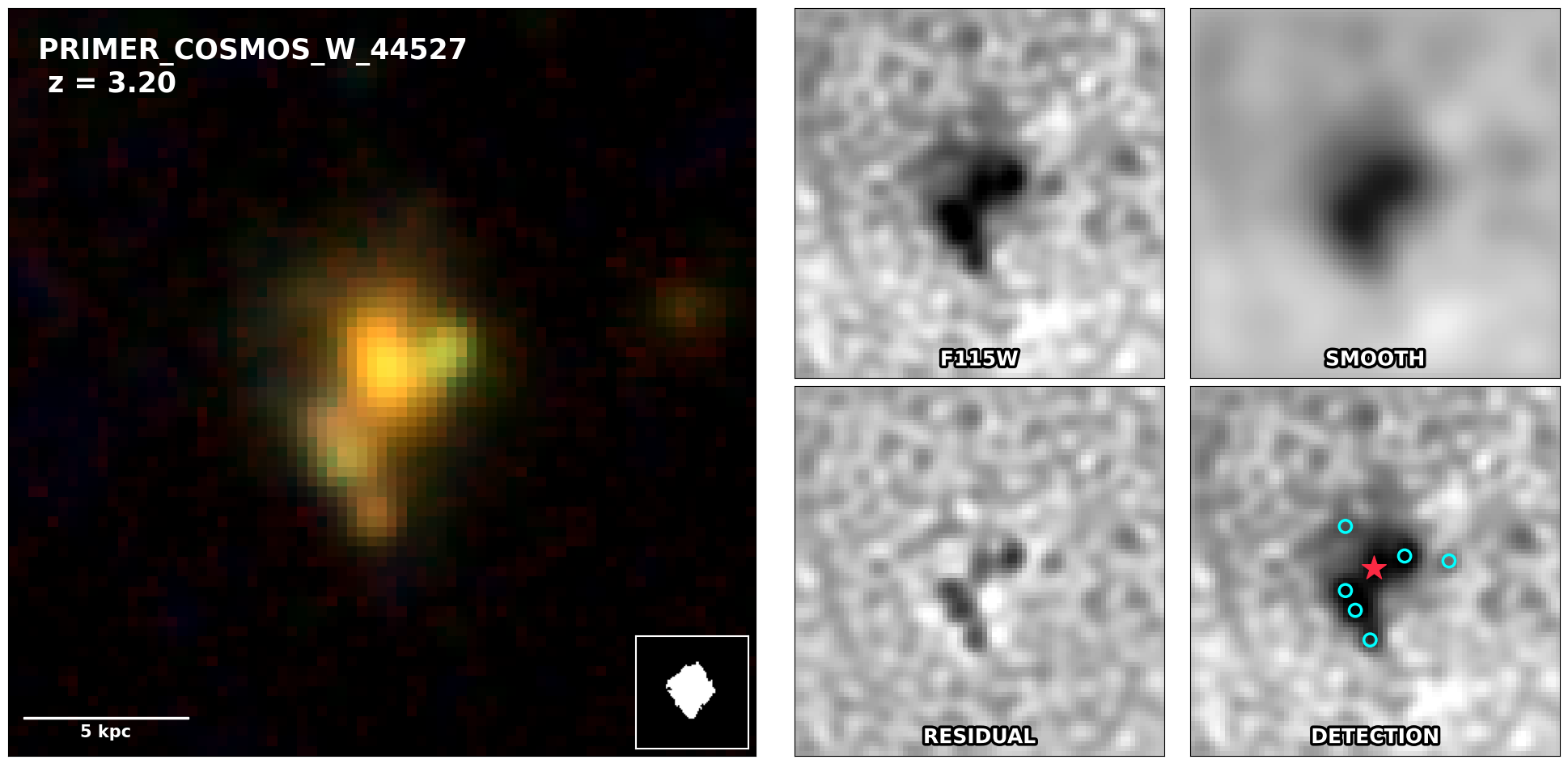}%
            \label{subfig:c}%
        }\hfill
        \subfloat{%
            \includegraphics[width=.48\linewidth]{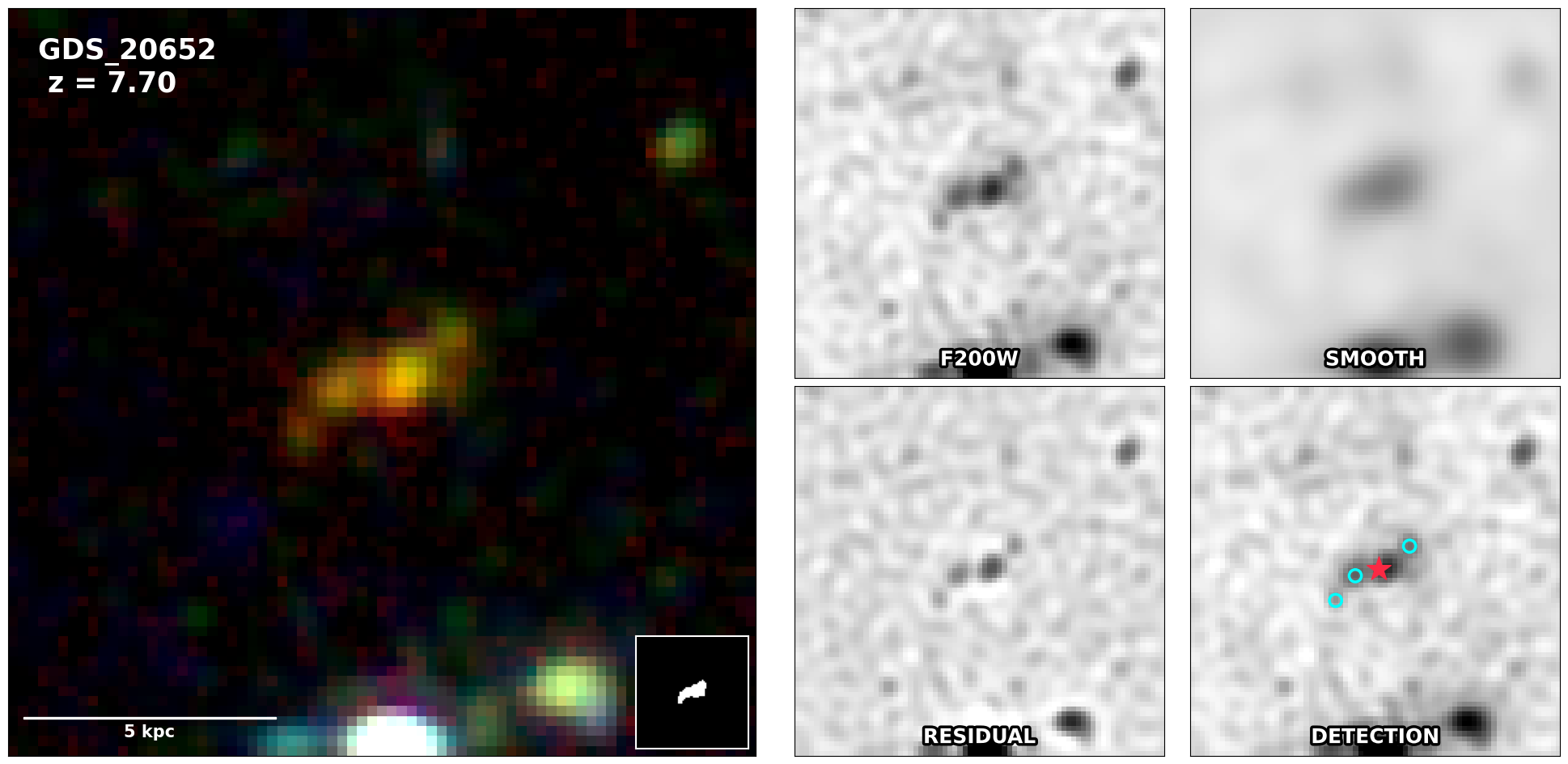}%
            \label{subfig:d}%
        }
        \caption{Summary of the clump detection process described in Section~\ref{sec:detection}. We show four example clumpy galaxies. For each galaxy, the left panel shows the RGB image constructed using F090W (blue), F200W (green), and F444W (red), with the inset showing the segmentation map of the target galaxy. The right panel illustrates each stage of the detection process: (top left) the detection band image at rest-frame UV; (top right) the smooth host-galaxy component reconstructed via starlet wavelet decomposition; (bottom left) the residual image after smooth component subtraction; and (bottom right) the final detection result, where the red star marks the galaxy centroid and cyan circles indicate the detected clumps. }
        \label{fig:example}
\end{figure*}
We detect clump candidates using smooth-subtracted galaxy images, obtained by subtracting a smooth (large-scale) host-galaxy component from the original rest-frame UV images. Our clump-detection pipeline largely follows the procedure described in \cite{sok2025stellar}, with several modifications.

To construct the smooth component, we adopt the starlet wavelet transform (Isotropic Undecimated Wavelet Transform), following \citet{kalita2025near} and \citet{sok2025stellar}. This method is based on the formalism of \citet{starck2007undecimated} and is well suited for astronomical image processing \citep{bacon2021muse, rojas2022search, mastromarino2024resolving, ellien2025euclid, chandler2026nsf}. The starlet transform decomposes the galaxy light distribution into a set of images with progressively increasing spatial scales, without requiring any prior assumptions about the galaxy morphology.

The starlet transform is performed using the \textsc{scarlet} package \citep{melchior2018scarlet}, adopting a scale of 5, which decomposes each image into six starlet scales. We define the smooth component as images with spatial scales larger than the PSF size, i.e.\ \added{$0.\!''16$}. To identify the corresponding starlet scales, we measure the effective full width at half maximum (FWHM) associated with each scale by injecting a point source into the image, applying the same starlet decomposition, and measuring the resulting FWHM in each reconstructed scale. We find that the FWHM values for starlet scales 1–6 are $0.\!''04$, $0.\!''08$, $0.\!''18$, $0.\!''37$, $0.\!''75$, and $1.\!''82$, respectively. Based on this calibration, we construct the smooth component by reconstructing the starlet-decomposed image using scales 3–6.

\added{Clump candidates are identified in the smooth-subtracted images using the source detection and deblending algorithms implemented in \textsc{photutils} \citep{bradley2025astropy}. We adopt a detection threshold of $3\sigma$ and require a minimum of three connected pixels for each detected source. A summary of the clump detection procedure is presented in Figure~\ref{fig:example}.}

\subsection{Detection Completeness}
\begin{figure*}
    \centering
    \includegraphics[width=\linewidth]{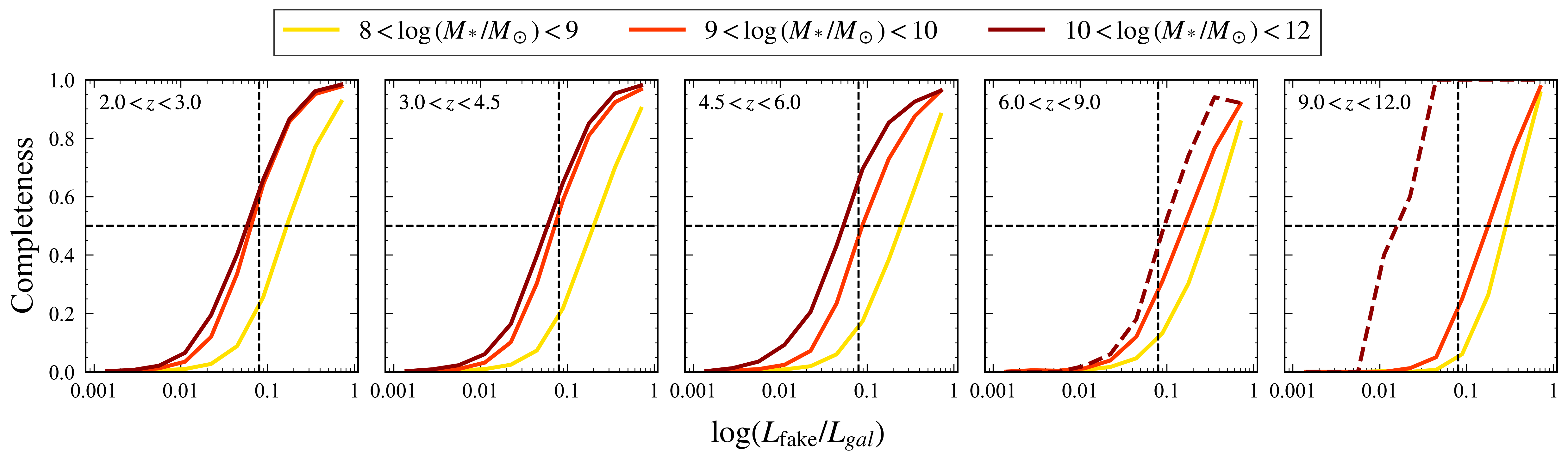}
    \caption{Completeness curves in five redshift bins. \textit{Horizontal line} (dashed):
    50\% completeness limit. \textit{Vertical line} (dashed): relative luminosity at 8\% following the rest-frame clump definition of \citet{guo2015clumpy}.
    \textit{Solid curve}: completeness curve for each stellar mass bin, shown in different colors. \textit{Dotted curve}: completeness curve for stellar mass bins containing fewer than 10 galaxies.}
    \label{fig:completeness}
\end{figure*}

We estimate the completeness of our clump detection algorithm through injection-recovery simulations, in which synthetic clumps are injected into real galaxy images and recovered using the same detection pipeline. Since clumps are mostly unresolved, synthetic clumps are constructed from the PSF model and added directly to the original host galaxy images. We define the detection completeness as the fraction of injected clumps successfully recovered at a given fractional luminosity. The 50\% completeness limit is defined as the fractional luminosity at which the recovery probability reaches 50\%.

We perform the completeness simulation in stellar mass bins in each detection band for the corresponding redshift bins. \added{In each bin, we randomly select 500 (or all galaxies when fewer are available) galaxies and inject one artificial clump}. For each injected clump, we randomly assign a relative luminosity ranging from 0.1\% to 100\% of the host galaxy luminosity in a uniform space and place it at a random position within the galaxy segmentation map. In each simulation, we apply the same clump-detection procedure described in the previous section and record whether the injected clump is successfully recovered.

We determine the completeness limit on each bin by modeling the completeness fraction as a function of clump fractional luminosity with a sigmoid function following \citet{sok2025stellar}, defined as,
\begin{equation}
    C(f_L) = \frac{1}{1+e^{-k(f_L-f_{L,0})}}
\end{equation}
where $k$ and $f_{L,0}$ are fitted parameters. Figure~\ref{fig:completeness} shows the results, and Table~\ref{tab:completeness} summarizes the relative luminosity at 50\% completeness for each bin. Where a stellar mass bin contains fewer than 10 galaxies, we adopt the 50\% completeness limit from the adjacent lower-mass bin. This applies to galaxies with $\log{(M_*/M_\odot)} = 10.0$--$12.0$ in two redshift bins, $6.0< z < 9.0$ and $9.0 < z < 12.0$. 

Overall, at higher stellar mass and lower redshift, the 50\% completeness limit is reached at lower relative luminosities (down to $6\%$), indicating that clumps are detected even when they contribute a small fraction of the host galaxy light. Conversely, at higher redshift and lower stellar mass, higher relative luminosities of up to $\gtrsim33\%$ are required to reach 50\% completeness. Our results are broadly consistent with those of \citet{de2025fraction}, who use a different clump identification method, though our completeness is somewhat lower. This difference likely reflects the shallower depth of our data, as \citet{de2025fraction} use imaging from the JADES survey with $5\sigma$ limiting magnitudes of $\sim29.5$~mag per band.

\begin{deluxetable}{cccc}
\tablecaption{Summary of Our Sample, Detection Filters, and Clumps Relative Luminosity $(L_{clump}/L_{gal})$ at 50\% Completeness Rate \label{tab:completeness}}
\tablehead{
\colhead{\parbox[c][1.25cm][c]{1.5cm}{\centering Redshift \\ Range (Filter)}} &
\colhead{\parbox[c]{2cm}{\centering Mass Range \\ $\log{(M_*/M_\odot)}$}} &
\colhead{\parbox[c]{1.5cm}{\centering Total \\ Galaxies}} &
\colhead{\parbox[c]{2.2cm}{\centering Relative Luminosity \\ $f_L(C=50\%)$}}}
\startdata
\multirow{3}{*}{\shortstack{$2.0-3.0$ \\ (F090W)}} & $8.0 - 9.0$ & 10324 & 19\% \\
 & $9.0 - 10.0$ & 6121 & 7\% \\
 & $10.0 - 12.0$ & 1224 & 7\% \\
\hline
\multirow{3}{*}{\shortstack{$3.0-4.5$ \\ (F115W)}} & $8.0 - 9.0$ & 7574 & 24\% \\
 & $9.0 - 10.0$ & 3597 & 8\% \\
 & $10.0 - 12.0$ & 504 & 7\% \\
\hline
\multirow{3}{*}{\shortstack{$4.5-6.0$ \\ (F150W)}} & $8.0 - 9.0$ & 2811 & 28\% \\
 & $9.0 - 10.0$ & 778 & 11\% \\
 & $10.0 - 12.0$ & 41 & 6\% \\
\hline
\multirow{3}{*}{\shortstack{$6.0-9.0$ \\ (F200W)}} & $8.0 - 9.0$ & 1104 & 33\% \\
 & $9.0 - 10.0$ & 215 & 19\% \\
 & $10.0 - 12.0$\tablenotemark{a} & 5 & 19\% \\
\hline
\multirow{3}{*}{\shortstack{$9.0-12.0$ \\ (F277W)}} & $8.0 - 9.0$ & 113 & 31\% \\
 & $9.0 - 10.0$ & 19 & 20\% \\
 & $10.0 - 12.0$\tablenotemark{a} & 2 & 20\% \\
\hline
Total & N/A & 34432 & N/A
\enddata
\tablenotetext{a}{For a stellar mass bin containing fewer than 10 galaxies, the 50\% completeness limit is adopted from the adjacent lower-mass bin at the same redshift.}
\end{deluxetable}

\subsection{Clump Selection} \label{sec:clumpsel}
We run our clump identification pipeline for all galaxies in our sample. We define clumps based on two distinct categories: photometric quality and spatial location. In terms of photometry, we constrain clumps based on their quality and detection probability as follows:

\begin{enumerate}
    \item Measured aperture photometry flux above 3$\sigma$ significance, to ensure robust photometry measurement.
    \item A fractional luminosity exceeding the 50\% completeness limit, following Table~\ref{tab:completeness}. 
\end{enumerate}

We also select clumps according to their spatial location as follows:
\begin{enumerate}
    \item[3.] Following the definition of off-center clumps, we select clumps that are located farther than \minr{$0.\!''2$} from the center of the host galaxy. This selection actively excludes the central bulge or pseudo-bulge of the galaxy.
    \item[4.] To prevent contamination from neighboring objects, we require that clumps be located entirely within the segmentation map of the host galaxy.
\end{enumerate}
We classify galaxies in our sample into two categories: clumpy galaxies and non-clumpy galaxies. In this study, a clumpy galaxy is defined as a galaxy with at least one off-center rest-frame UV clump. \added{We identify \nclumpy clumpy galaxies, which contain a total of \nclump clumps, and \nnonclumpy non-clumpy galaxies. }

\subsection{Clump Photometry}\label{sec:clumpphot}
\begin{figure*}
    \centering
    \includegraphics[width=\linewidth]{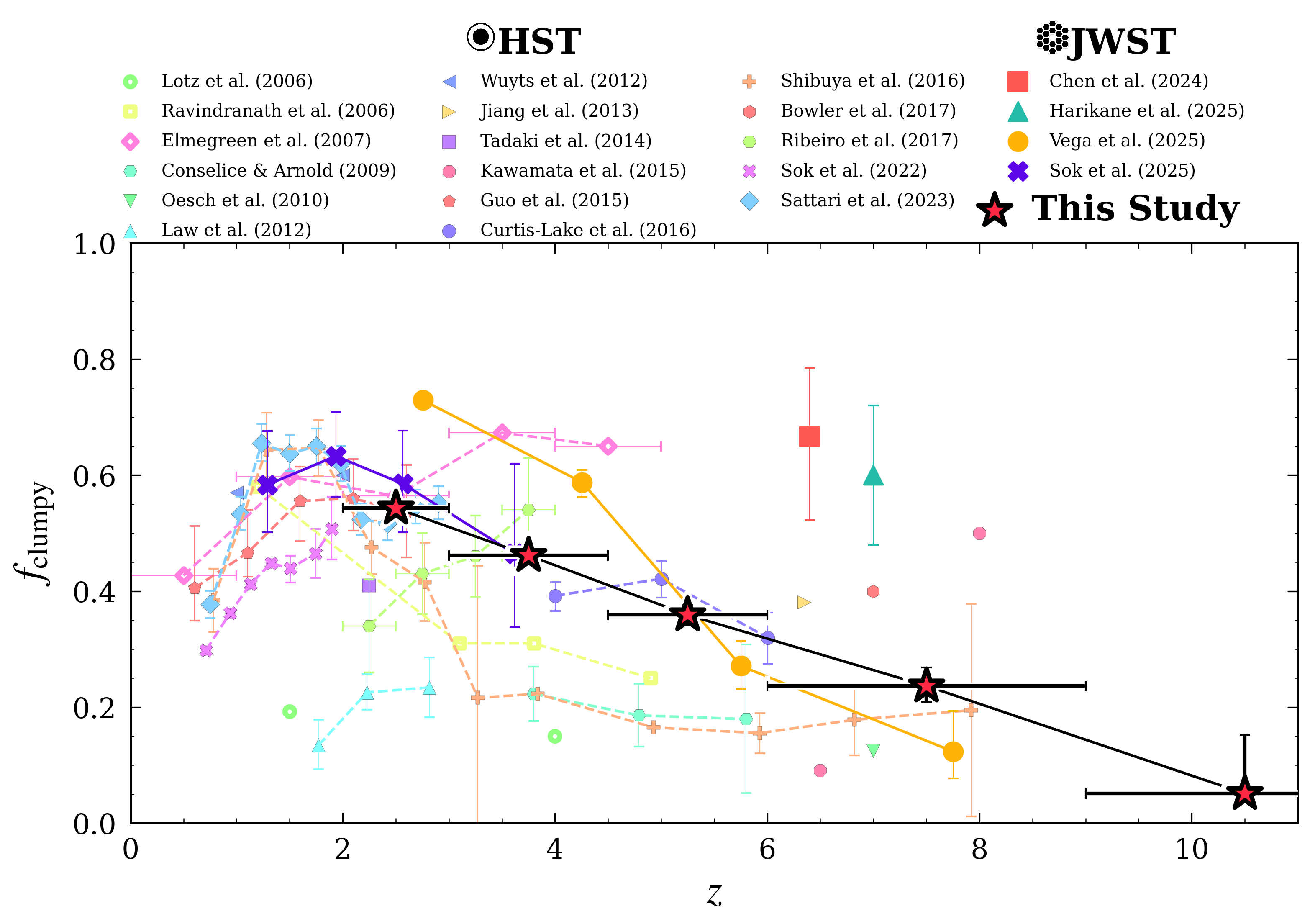}
    \caption{Clumpy fraction as a function of redshift. We show the completeness-corrected clumpy fraction for galaxies with stellar masses above $>10^9 \ M_\odot$ and compare it with previous HST and JWST measurements.}
    \label{fig:fraction}
\end{figure*}
To define clumps in our sample, we compute the clump-to-galaxy luminosity ratio, which requires accurate photometric measurements of individual clump candidates. Because clumps are embedded within their host galaxies, the measured clump flux is contaminated by the underlying galaxy light. Therefore, it is necessary to estimate and subtract the local background contribution from the host galaxy in order to recover the intrinsic clump flux.

\citet{sok2025stellar} explored three galaxy-light subtraction methods: (1) two-dimensional S\'ersic profile fitting, (2) smooth-component modelling using a wavelet transform, and (3) local background subtraction using an annular aperture around each clump. They found that the third method provides the most reliable results, as it minimizes both the underestimation and overestimation of clump masses. This approach has also been adopted by previous studies \citep{guo2018clumpy, sattari2023fraction}.

We measure the photometry of identified clump candidates using aperture photometry with local background subtraction. Since clumps are typically unresolved at JWST NIRCam resolution ($\sim0.\!''16$), clump fluxes are measured within a circular aperture of radius $r = 0.\!''2$ centered on the clump position. This aperture is chosen to capture the majority (${\sim}70\%$) of the clump flux while minimizing contamination from the surrounding host galaxy. \added{We also use this aperture factor to correct the final clump flux}. To estimate the local background, all other detected clump \grar{candidates} are masked using circular masks of radius $r = 0.\!''24$. Annular aperture photometry is then performed on the masked image, with an inner radius of $r_{\mathrm{in}} = 0.\!''24$ and an outer radius of $r_{\mathrm{out}} = 0.\!''36$, to characterize the host galaxy contribution at the location of each clump. This aperture configuration follows \citet{guo2018clumpy}, who found that these parameters yield the lowest outlier fraction in photometric redshift fitting. The background level is estimated as the median surface brightness within the annulus, scaled by the area of the clump aperture, and subtracted from the measured clump flux. This procedure yields the clump flux in each JWST bandpass.

\subsection{\added{Individual Clump SED Fitting}} \label{clumpsed}
\begin{figure*}
    \centering
    \includegraphics[width=\linewidth]{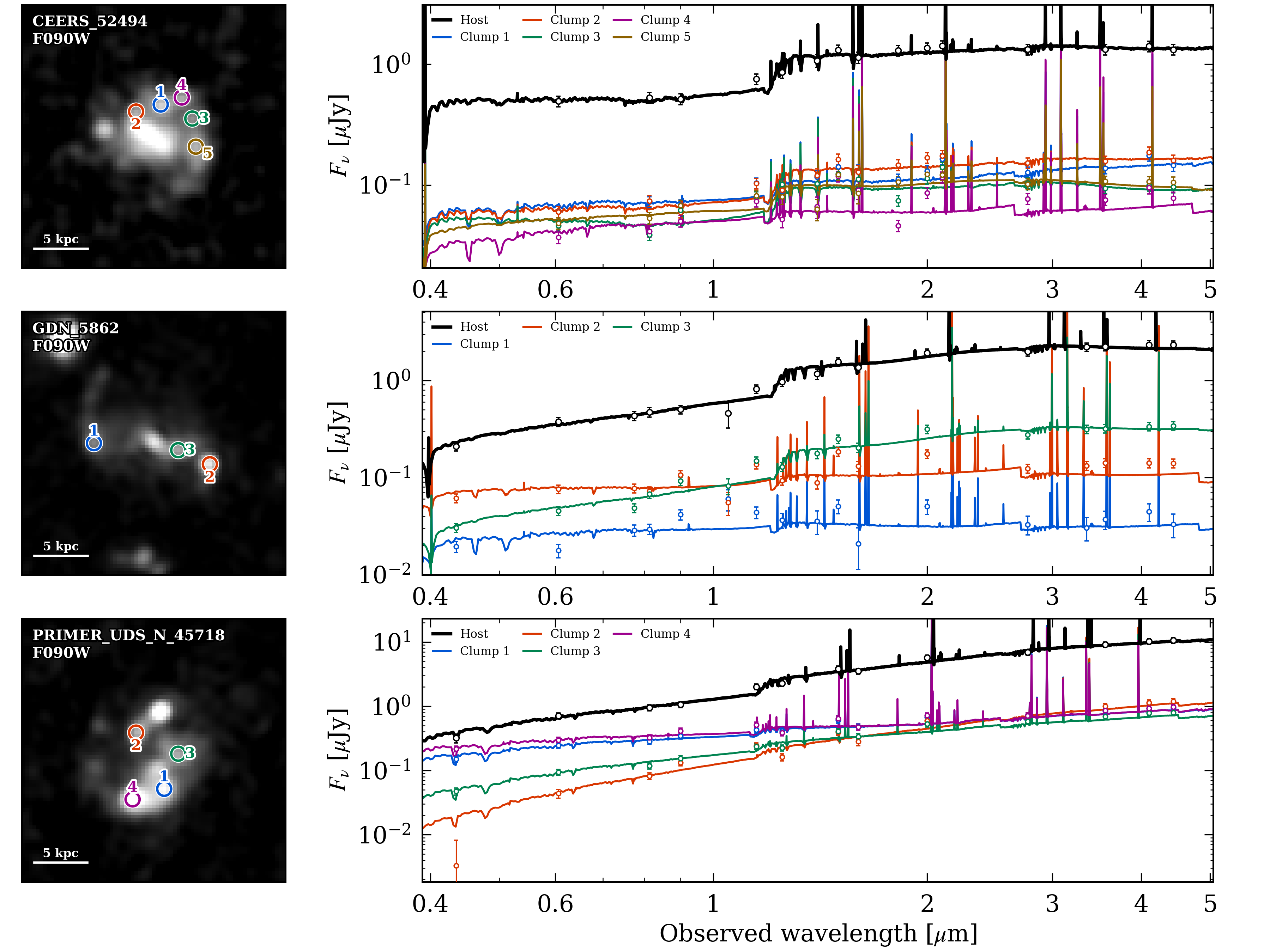}
    \caption{CIGALE SED fits for three clumpy galaxies, with one galaxy per row. Left: Rest-frame UV images (observed F090W) with the clumps retained in the final catalog marked by numbered, colored circles. Right: Best-fit SEDs for the host galaxy (thick black line) and its clumps (colored lines matching the markers in the left panel). Open circles with error bars show the observed photometry.}
    \label{fig:clumpsed}
\end{figure*}
\added{We perform SED fitting for individual clumps selected in Section~\ref{sec:clumpsel}, using the multiband photometry described in Section~\ref{sec:clumpphot}. The fitting is carried out with \textsc{cigale}, following the methodology outlined in Section~\ref{sec:sed}. Figure~\ref{fig:clumpsed} shows example SED fits for the selected host galaxies and their clumps.}

\section{Clumpy Galaxy Fraction} \label{sec:fraction}
\subsection{Redshift Dependence}
\begin{figure*}
    \centering
    \includegraphics[width=\linewidth]{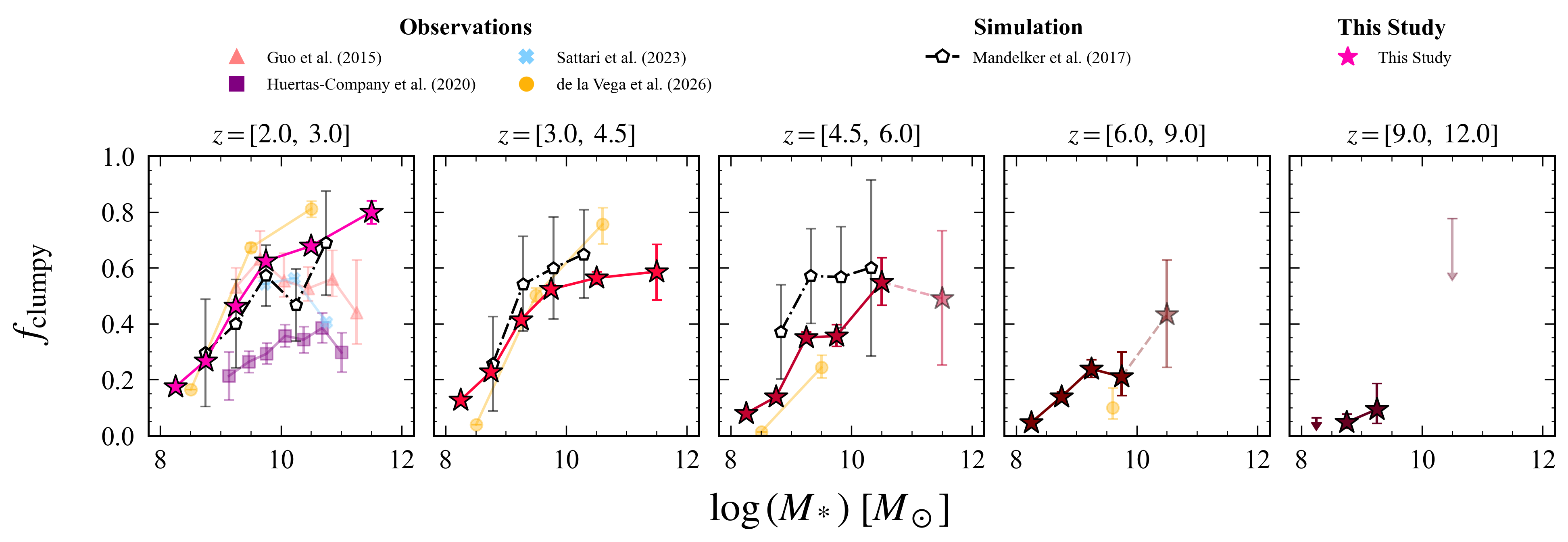}
    \caption{Clumpy fraction as a function of stellar mass. Panels show the redshift bins $2<z<3$, $3<z<4.5$, $4.5<z<6$, $6<z<9$, and $9<z<12$. Previous observational results and simulation predictions are shown for comparison. Points in bins containing fewer than ten galaxies ($N_{\rm gal}<10$) are displayed with reduced opacity, and connecting segments involving these points are dashed. For bins containing galaxies but no detected clumpy galaxies, downward arrows indicate the one-sided $95\%$ upper limits derived from binomial statistics.}
    \label{fig:fractionproperties}
\end{figure*}
We investigate the fraction of clumpy galaxies as a function of redshift following \citet{guo2015clumpy}. By investigating the clumpy galaxy fraction, we expect to see how this type of galaxy evolves through cosmic time. Clumpy galaxy fraction is defined as the ratio of the number of clumpy galaxies to the total galaxies in any defined bin ($f_{clumpy}=N_{clumpy}/N_{tot}$). We also correct for number with our completeness simulation results following the completeness correction formula from \citep{guo2015clumpy}. Uncertainties are estimated based on Wilson's binomial confidence interval \citep{wilson1927probable}. 
\begin{multline}
    f^{cor}_{clumpy} = f_{clumpy} + \frac{1}{n_c} \left(\frac{1}{X}-1\right)f_{clumpy}\\ - \frac{1}{n_c} \left(\frac{1}{X}-1\right)f_{clumpy}^2 
\end{multline}
where $f^{cor}_{clumpy}$ is the incompleteness-corrected clumpy galaxy fraction, $f_{clumpy}$ is the uncorrected clumpy galaxy fraction, $n_c$ is the typical number of clumps in clumpy galaxy, and $X$ is the completeness fraction. Here, we use $n_c=2$ following \citet{guo2015clumpy}.

We present the clumpy galaxy fraction as a function of redshift in Figure~\ref{fig:fraction}. \added{To ensure a consistent comparison with previous studies, we restrict our calculation of the clumpy galaxy fraction to galaxies with $\log(M_*/M_\odot)>9.0$.} We also compare our results with previous studies based on HST imaging obtained using the WFC3 and ACS instruments \citep{lotz2006rest, ravindranath2006morphological, elmegreen2007resolved, conselice2009structures, oesch2010structure, law2012hst, wuyts2012smooth, jiang2013physical, tadaki2014nature, kawamata2015sizes, guo2015clumpy, curtis2016non, shibuya2016clumpy, bowler2017unveiling, ribeiro2017vimos, sok2022finite, sattari2023fraction} and also recent studies with JWST NIRCam \citep{chen2023jwst, harikane25uvlf, de2025fraction, sok2025stellar}. As shown by the black star markers in Figure~\ref{fig:fraction}, our study reveals that $f_{clumpy}$ peaks at approximately \minr{$\sim$55\%} at $z \approx 2-3$, consistent with the peak around cosmic noon reported in previous studies extending to lower redshifts. The clumpy fraction declines toward higher redshift, reaching approximately $5\%$ at our highest redshift bin ($z=9-12$). The evolution of $f_{clumpy}$ in our sample exhibits a notably shallower slope across $z \sim 2$ to \minr{$z \sim 12$} compared to previous findings from the HST study \citep[plus marker;][]{shibuya2016clumpy} and similar study from the JWST study \citep[red circle marker;][]{de2025fraction}.

Earlier studies, such as \citet{guo2015clumpy} (red pentagon markers), investigated the prevalence of clumpy morphologies over $0.5<z<3$ and found a significant decline toward lower redshifts, particularly among massive galaxies ($\log(M_*/M_\odot)>9.0$). The clumpy galaxy fraction decreased from $\sim55\%$ at $z\sim2$ to $\sim15\%$ at $z\sim0.5$. Our study complements these findings by extending the investigation to $z>2$. \added{In this redshift range, our measured clumpy galaxy fractions are generally consistent with those reported in previous HST- and JWST-based studies \citep{elmegreen2007resolved, guo2015clumpy, shibuya2016clumpy, sattari2023fraction, sok2025stellar}. However, we find a discrepancy compared with the recent study by \citet{de2025fraction}. When our sample is split by field, our GOODS-North and GOODS-South fractions agree with those of \citet{de2025fraction} and show a similar redshift slope, whereas CEERS, PRIMER-COSMOS, and PRIMER-UDS show lower fractions and shallower slopes. The offset is therefore largely driven by field-to-field variance, as the JADES sample is limited to the GOODS fields; the deeper JADES imaging may also contribute.}

\added{At higher redshifts ($z>6$), our measured clumpy galaxy fractions are also consistent with previous statistical studies of clumpy galaxies, including \citet{shibuya2016clumpy} and \citet{de2025fraction}.} \added{Studies based on visually classified disturbed or multi-component morphologies, or on UV-bright samples, report higher fractions \citep{kawamata2015sizes, bowler2017unveiling, chen2023jwst, harikane25uvlf}, likely reflecting their different definitions of clumpy galaxies.}

\subsection{\added{Stellar Mass Dependence}}
We further investigate the clumpy galaxy fraction as a function of stellar mass in different redshift bins, as illustrated in Figure~\ref{fig:fractionproperties}. We compare our results with previous observational studies \citep{guo2015clumpy, huertas2020stellar, sattari2023fraction, de2025fraction} and the VELA simulation \citep{mandelker2017giant}. Overall, our results show an increasing clumpy galaxy fraction with stellar mass. At lower redshifts ($z=2$--$3$), the fraction increases steadily from $\sim20\%$ at $\log(M_*/M_\odot)\sim8$ to $\sim60\%$ at $\log(M_*/M_\odot)\sim10$, \added{followed by a more gradual increase to $\sim80\%$ at $\log(M_*/M_\odot)\sim11.5$.} This increasing trend is broadly consistent with the VELA simulation \citep{mandelker2017giant} and \added{the JWST-based observational study by \citet{de2025fraction}. }

\added{However, a discrepancy emerges at the massive end when compared with previous HST-based studies, which report a declining clumpy galaxy fraction with increasing stellar mass. We initially considered whether this discrepancy could arise from our stellar-mass-dependent clump selection criterion, which adopts a lower minimum fractional luminosity for clumps in more massive galaxies, potentially allowing a larger number of galaxies to be classified as clumpy. However, we find that the increasing trend persists even when applying a fixed minimum fractional luminosity threshold across all stellar masses, including thresholds as high as $\sim40\%$. This suggests that the observed discrepancy cannot be explained solely by our mass-dependent clump selection criterion. Instead, it may partly reflect JWST's improved sensitivity and spatial resolution, which enable the identification of smaller and fainter substructures within massive galaxies that may have remained unresolved or undetected in previous HST observations.}

\added{At higher redshifts ($3 < z < 12$), spanning the four redshift bins beyond the peak of the clumpy fraction, we compare our results with \grar{\citet{mandelker2017giant}} and \citet{de2025fraction}, where available. At $3 < z < 4.5$, our clumpy fractions rise from $\sim15\%$ at $\log(M_*/M_\odot) \simeq 8$ to $\sim55\%$ at $\log(M_*/M_\odot) \simeq 10$, broadly consistent with both comparison studies. However, at the massive end, \citet{de2025fraction} find a higher fraction of $\sim75\%$ at $\log(M_*/M_\odot) = 10.5$, while our trend flattens at $\sim60\%$. At $4.5 < z < 6$, we find broad agreement with \grar{\citet{mandelker2017giant}} across the mass range probed, with fractions increasing from $\sim5\%$ at $\log(M_*/M_\odot) \gtrsim 8$ to $\sim50\%$ at $\log(M_*/M_\odot) \simeq 10.5$, and with \citet{de2025fraction} at $\log(M_*/M_\odot) < 9$. At $6<z<9$, the clumpy fraction remains substantially lower than at earlier redshift bins, with an apparent increase toward higher stellar masses. However, the limited statistics at the massive end prevent a firm assessment of the mass dependence. In the highest redshift bin ($9 < z < 12$), reliable clumpy fraction measurements are limited to $\log(M_*/M_\odot) = 8.5-9.5$, where we find fractions of $5-10\%$.}

\section{Host Galaxy Physical Properties} \label{sec:properties}

\begin{figure*}
    \centering
    \includegraphics[width=\linewidth]{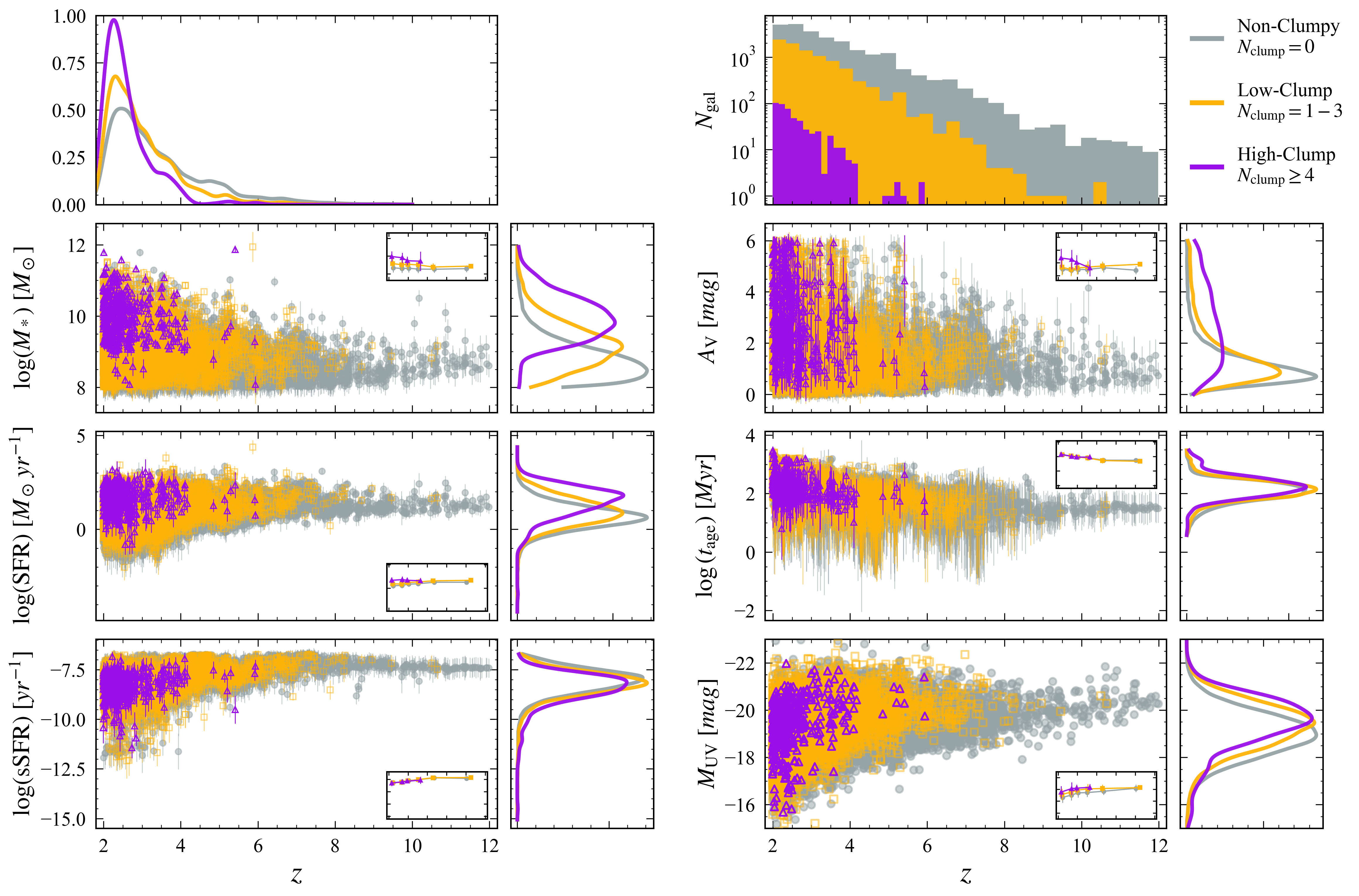}
    \caption{Distribution of parameters plotted against redshift for three galaxy classifications: non-clumpy galaxies ($N_{clump}=0$), low-clump galaxies ($N_{clump}=1-3$), and high-clump galaxies ($N_{clump}\geq4$). The top row shows the redshift distribution of our sample (left) and the number distribution of each galaxy type (right). \textit{Left panel}: scatter plot for each galaxy. \textit{Inset panel}: median trend over redshifts. \textit{Right panel}: corresponding smoothed distribution derived from kernel density estimation (KDE). MWU test results for each galaxy classification are also shown in the right panels.}
    \label{fig:properties}
\end{figure*}

\begin{figure*}
    \centering
    \includegraphics[width=0.85\linewidth]{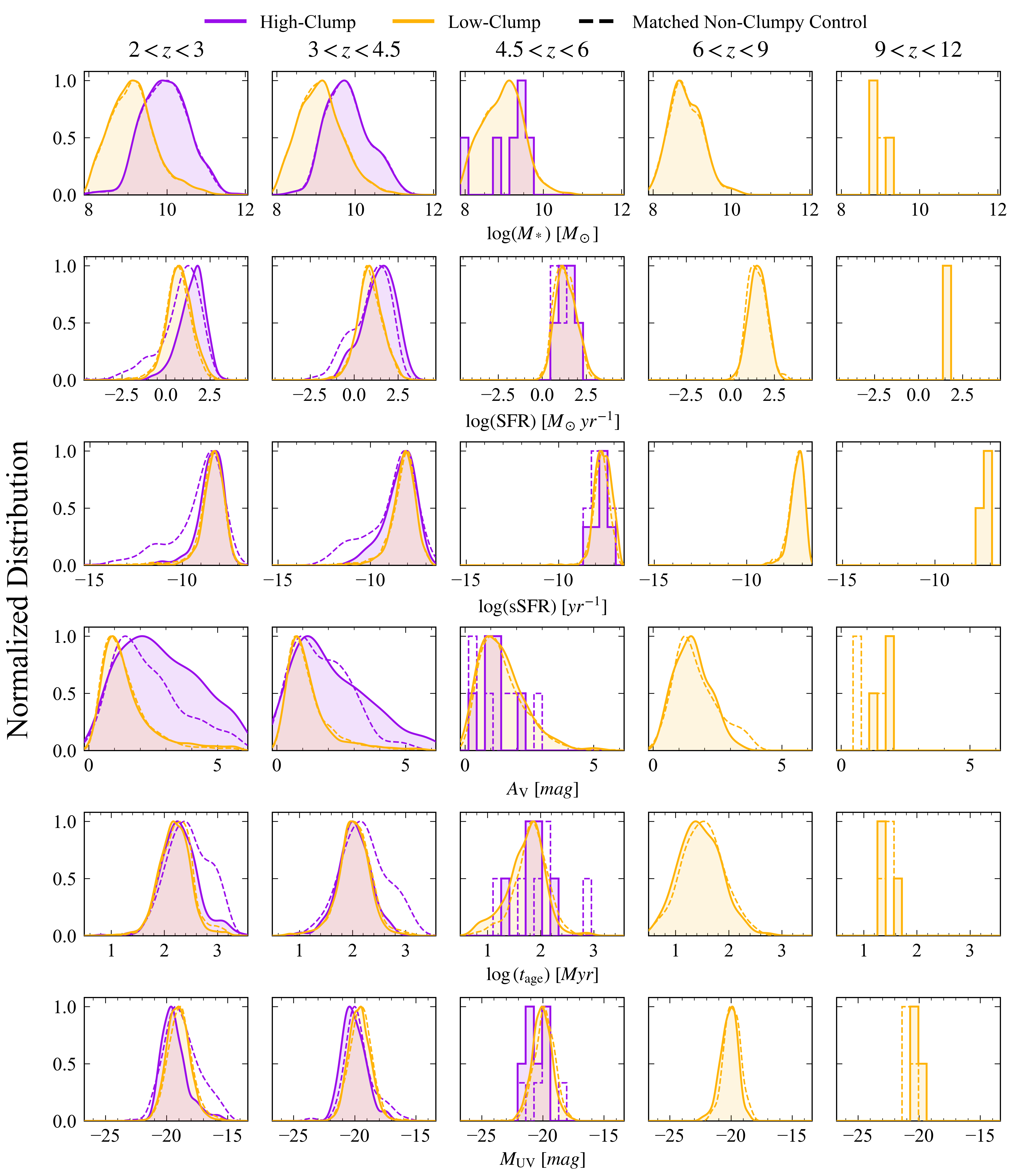}
    \caption{The distribution of properties on redshift- and mass-matched sample. We compare each type of clumpy galaxies, i.e., low-clump (orange) and high-clump (purple), with the mass-matched control sample on non-clumpy galaxies. On low statistics sample ($N_{\rm gal} < 10$), we show the distribution as histogram.}
    \label{fig:propmass}
\end{figure*}

We investigate possible correlations between galaxy global properties and their likelihood of hosting clumps, motivated by \cite{sok2025stellar}. The properties of our sample galaxies are presented in Figure~\ref{fig:properties}. We take a different approach from \cite{sok2025stellar}. In their study, the dataset is deeper, which enables the detection of more clumps per galaxies with up to 12 clumps. They therefore treat clump number as a continuous quantity rather than dividing galaxies into discrete groups. We instead divide our sample into three classifications: non-clumpy galaxies ($N_{\rm clump} = 0$), low-clump galaxies \added{($N_{clump}=1-3$), and high-clump galaxies ($N_{\rm clump} \geq 4$).}

\added{We first examine stellar mass, SFR, and sSFR, followed by dust attenuation and stellar age. All of these quantities are subject to uncertainties associated with SED modelling, although stellar age and dust attenuation are particularly sensitive to degeneracies among the adopted model parameters and therefore should interpreted with caution. For each property, we show its distribution through kernel density estimation. }

Our sample spans a redshift range of \added{$z=2$--$12$}. At high redshifts ($z>6$), the population is dominated by non-clumpy galaxies. Both non-clumpy and low-clump galaxies are found up to $z\sim10$, while high-clump galaxies are predominantly found at lower redshifts, extending up to $z\sim6$. \added{We note that the property distributions presented in Figure~\ref{fig:properties} are constructed over the full redshift range for each galaxy type. Therefore, differences in the redshift distributions of these populations may contribute to the observed differences in their physical properties.}

\added{To complement our analysis, Figure~\ref{fig:propmass} compares low- and high-clump galaxies with their respective mass-matched non-clumpy control samples within the same redshift bins. For each redshift bin, we divide each clumpy population and the non-clumpy sample into stellar mass bins of width 0.1 dex. Within each mass bin, we randomly select equal numbers of galaxies from both populations, with the number determined by the smaller sample. This procedure produces control samples with the same binned stellar mass distributions as their corresponding clumpy populations. We report the median differences in galaxy properties in Table~\ref{tab:property}, with 95\% confidence intervals estimated by bootstrapping the mass-matched samples. Our discussion draws on both Figure~\ref{fig:properties} and Figure~\ref{fig:propmass}.}

In terms of stellar mass, both types of clumpy galaxies show significantly higher stellar masses compared to non-clumpy galaxies. This finding is consistent with \cite{sok2025stellar}, which also uses a JWST data. However, this tendency could be attributed to an observational bias: massive galaxies are expected to be brighter, making clump detection easier. Nonetheless, the persistence of this trend after correcting for detection incompleteness, as shown in Figure~\ref{fig:fractionproperties}, suggests that observational and detection limit alone may not account for the stellar mass dependence. This is further supported by the \texttt{VELA} simulation \citep{mandelker2017giant}, which shows that clumpy galaxies are indeed biased toward higher masses even at higher redshifts ($z > 4$). However, when we focus our on the differences of low-clump galaxies and high-clump galaxies, these differences may be affected by the observational bias, as clumps in brighter or more massive galaxies are easier to detect and have a higher completeness rate. 

Due to the tendency of clumpy galaxies to occupy the more massive end of the stellar mass distribution, they also exhibit higher SFRs, consistent with the star-forming main sequence \citep[SFMS; e.g.,][]{speagle2014highly, popesso2023main}. This could suggest that there is a different mechanism triggering star formation on the low-clump and high-clump systems. 

\added{Figure~\ref{fig:propmass} further shows that low-clump and high-clump galaxies occupy different stellar mass distributions, which contribute to their differences in SFR. After mass matching, low-clump galaxies exhibit modest median SFR and sSFR offsets relative to their non-clumpy controls at $z < 6$, with several offsets consistent with zero within the uncertainties. In contrast, high-clump galaxies show larger positive SFR (0.53 dex) and sSFR (0.32) offsets at $2 < z < 3$, suggesting enhanced star formation activity relative to non-clumpy galaxies of similar stellar mass. Positive median offsets (0.37 dex for SFR and 0.09 for sSFR) are also found at $3 < z < 4.5$, although their uncertainties include zero. At $4.5 < z < 6$, the small high-clump sample prevents a confident conclusion. We also identify extended tails toward lower SFRs and sSFRs, primarily associated with massive galaxies undergoing quenching, which are retained in our sample. To assess the influence of quiescent galaxies on these results, we repeat the analysis after excluding them, as summarized in Table~\ref{tab:property}. Excluding quiescent galaxies substantially reduces the median SFR and sSFR offsets for high-clump galaxies at $2 < z < 3$, while the offsets for low-clump galaxies remain relatively unchanged. Nevertheless, the positive offsets for high-clump galaxies remain statistically significant, suggesting that their enhanced star formation activity cannot be attributed solely to differences in the quiescent galaxy populations.}

Turning to the secondary parameters, we first examine the dust attenuation properties of each galaxy type. In Figure~\ref{fig:properties}, the three classifications show significant differences from one another, with most galaxies residing at low dust attenuation, particularly among non-clumpy and low-clump galaxies. As the clump number increases, the host galaxy tends to be more dust-attenuated, with a larger scatter. This tendency is most pronounced in high-clump galaxies, which exhibit both a higher median and larger scatter in dust attenuation.

We attribute this trend to the well-established relationship between stellar mass and dust attenuation, confirmed out to $z\sim2$ \citep{reddy2015mosdef, whitaker2017constant, matharu2023first} and recently extended to $z\sim7$ \citep{woodrum2025jades}, where higher stellar mass corresponds to higher dust attenuation. Since clumpy galaxies in our sample are biased toward higher stellar masses, the dust attenuation trend across clump classifications likely reflects this underlying mass dependence rather than a direct effect of clumpiness itself.

\added{The mass dependence of dust attenuation may partly explain our findings. As shown in Figure~\ref{fig:propmass} and Table~\ref{tab:property}, the low-clump sample exhibits a dust attenuation distribution similar to that of its mass-matched non-clumpy controls, with median offsets close to zero. In contrast, high-clump galaxies exhibit a broader attenuation distribution and a positive median offset of $0.64$ mag at $2 < z < 3$. A smaller positive offset of $0.11$ mag is found at $3 < z < 4.5$, although its 95\% confidence interval includes zero. When quiescent galaxies are excluded, the positive attenuation offset of high-clump galaxies at $2<z<3$ decreases from 0.64 to 0.17 mag, becoming consistent with zero within the uncertainties. This suggests that differences in the composition of the galaxy populations contribute to the observed attenuation offset.}

\added{Although stellar mass alone does not fully account for the attenuation differences in the full sample, the reduced offset after excluding quiescent galaxies highlights the importance of the star-forming properties of the galaxy populations. Additional factors related to the ISM, such as gas content, dust geometry, or star-forming conditions, may also contribute to the observed differences. However, our results do not provide sufficient evidence to isolate their individual contributions.}

Turning to mass-weighted stellar age, the three galaxy types exhibit broadly similar distributions before mass matching. The presence of clumps may depend more strongly on the gas supply in the host galaxy, particularly the availability of cold gas streams \citep{dekel2009formation}, than on the age of its stellar population. Clumps may therefore form at different stages of galaxy evolution, provided that the physical conditions required for gravitational instability ($Q \lesssim 1$) are satisfied. This scenario is consistent with the similar redshift evolution of the clumpy fraction and the CSFRD, both of which peak around $z \sim 2$ before declining toward lower redshifts \citep{guo2015clumpy, shibuya2025galaxy}. As gas accretion rates decline with cosmic time, fewer galaxies may maintain the high gas fractions conducive to disk fragmentation, potentially contributing to the declining prevalence of clumpy galaxies.

\added{After controlling for stellar mass and redshift, however, the median stellar age offsets indicate that clumpy galaxies tend to be younger than their non-clumpy controls, consistent with a larger contribution from recently formed stars. The influence of young clumps on the integrated mass-weighted stellar age depends on their contribution to the total stellar mass rather than their luminosity alone. The observed age offsets may therefore reflect differences in the overall star formation histories of the host galaxies, in addition to the contribution of their visible clumps. This interpretation is also consistent with the enhanced star formation activity observed in high-clump galaxies.}

Finally, we investigate the UV absolute magnitude ($M_{\mathrm{UV}}$) as a tracer of the total UV light contribution. Since our clump identification is based on rest-frame UV imaging, a positive correlation between clump number and host UV luminosity is expected. \added{This trend is clearly observed both in Figure~\ref{fig:properties} and Figure~\ref{fig:propmass}}, with galaxies hosting more clumps exhibiting brighter UV emission. Given that $M_{\mathrm{UV}}$ is also a proxy for SFR, this result further implies that galaxies with a higher number of clumps tend to have elevated star formation activity.

\begin{deluxetable*}{@{}cccccc@{}}[t!]
\tablewidth{\textwidth}
\tabletypesize{\normalsize}
\tablecaption{Median Property Differences between Clumpy Galaxies and Their Mass-matched Non-clumpy Controls \label{tab:property}}
\tablehead{
\colhead{} & \colhead{} & \multicolumn{2}{c}{All galaxies} & \multicolumn{2}{c}{Quiescent excluded} \\
\colhead{Property} & \colhead{Redshift} & \colhead{Low-Clump} & \colhead{High-Clump} & \colhead{Low-Clump} & \colhead{High-Clump}}
\startdata
\multirow{5}{*}{$\log M_*$} & $2.0-3.0$ & $0.00^{+0.03}_{-0.03}$ & $0.00^{+0.09}_{-0.13}$ & $-0.01^{+0.02}_{-0.02}$ & $-0.01^{+0.10}_{-0.09}$ \\
 & $3.0-4.5$ & $-0.00^{+0.04}_{-0.03}$ & $0.03^{+0.15}_{-0.19}$ & $0.01^{+0.03}_{-0.04}$ & $-0.01^{+0.19}_{-0.17}$ \\
 & $4.5-6.0$ & $0.00^{+0.08}_{-0.08}$ & $-0.00^{+0.89}_{-0.92}$\tablenotemark{a} & $-0.00^{+0.08}_{-0.08}$ & $0.03^{+1.02}_{-0.80}$\tablenotemark{a} \\
 & $6.0-9.0$ & $-0.02^{+0.15}_{-0.11}$ & \nodata & $-0.01^{+0.14}_{-0.11}$ & \nodata \\
 & $9.0-12.0$ & $0.02^{+0.30}_{-0.33}$\tablenotemark{a} & \nodata & $-0.01^{+0.34}_{-0.34}$\tablenotemark{a} & \nodata \\
\hline
\multirow{5}{*}{$\log {\rm SFR}$} & $2.0-3.0$ & $0.11^{+0.03}_{-0.03}$ & $0.53^{+0.19}_{-0.15}$ & $0.06^{+0.03}_{-0.03}$ & $0.27^{+0.13}_{-0.14}$ \\
 & $3.0-4.5$ & $0.06^{+0.05}_{-0.04}$ & $0.37^{+0.27}_{-0.43}$ & $0.02^{+0.04}_{-0.04}$ & $0.15^{+0.30}_{-0.36}$ \\
 & $4.5-6.0$ & $0.05^{+0.11}_{-0.10}$ & $0.10^{+0.64}_{-0.87}$\tablenotemark{a} & $0.07^{+0.09}_{-0.11}$ & $-0.28^{+0.84}_{-0.67}$\tablenotemark{a} \\
 & $6.0-9.0$ & $0.10^{+0.15}_{-0.19}$ & \nodata & $0.00^{+0.19}_{-0.14}$ & \nodata \\
 & $9.0-12.0$ & $0.14^{+0.05}_{-0.22}$\tablenotemark{a} & \nodata & $0.06^{+0.23}_{-0.17}$\tablenotemark{a} & \nodata \\
\hline
\multirow{5}{*}{$\log {\rm sSFR}$} & $2.0-3.0$ & $0.07^{+0.03}_{-0.03}$ & $0.32^{+0.21}_{-0.16}$ & $0.07^{+0.02}_{-0.03}$ & $0.18^{+0.11}_{-0.12}$ \\
 & $3.0-4.5$ & $-0.01^{+0.03}_{-0.04}$ & $0.09^{+0.34}_{-0.22}$ & $-0.04^{+0.03}_{-0.04}$ & $0.12^{+0.23}_{-0.25}$ \\
 & $4.5-6.0$ & $0.07^{+0.06}_{-0.06}$ & $0.09^{+0.54}_{-0.53}$\tablenotemark{a} & $0.06^{+0.07}_{-0.08}$ & $-0.16^{+0.43}_{-0.69}$\tablenotemark{a} \\
 & $6.0-9.0$ & $0.02^{+0.12}_{-0.13}$ & \nodata & $0.02^{+0.11}_{-0.13}$ & \nodata \\
 & $9.0-12.0$ & $0.16^{+0.08}_{-0.33}$\tablenotemark{a} & \nodata & $0.24^{+0.03}_{-0.46}$\tablenotemark{a} & \nodata \\
\hline
\multirow{5}{*}{$A_V$} & $2.0-3.0$ & $0.01^{+0.03}_{-0.03}$ & $0.64^{+0.26}_{-0.27}$ & $-0.02^{+0.03}_{-0.04}$ & $0.17^{+0.27}_{-0.34}$ \\
 & $3.0-4.5$ & $-0.00^{+0.04}_{-0.03}$ & $0.11^{+0.78}_{-0.47}$ & $-0.02^{+0.04}_{-0.04}$ & $0.08^{+0.69}_{-0.53}$ \\
 & $4.5-6.0$ & $0.04^{+0.10}_{-0.13}$ & $-0.23^{+1.25}_{-0.97}$\tablenotemark{a} & $0.08^{+0.11}_{-0.14}$ & $-0.57^{+0.95}_{-0.82}$\tablenotemark{a} \\
 & $6.0-9.0$ & $0.03^{+0.17}_{-0.23}$ & \nodata & $-0.02^{+0.15}_{-0.24}$ & \nodata \\
 & $9.0-12.0$ & $1.14^{+0.31}_{-1.37}$\tablenotemark{a} & \nodata & $-0.13^{+0.65}_{-0.74}$\tablenotemark{a} & \nodata \\
\hline
\multirow{5}{*}{$\log t_{age}$} & $2.0-3.0$ & $-0.05^{+0.02}_{-0.01}$ & $-0.17^{+0.07}_{-0.06}$ & $-0.04^{+0.01}_{-0.02}$ & $-0.13^{+0.06}_{-0.05}$ \\
 & $3.0-4.5$ & $-0.02^{+0.02}_{-0.02}$ & $-0.17^{+0.11}_{-0.09}$ & $-0.02^{+0.02}_{-0.01}$ & $-0.14^{+0.08}_{-0.11}$ \\
 & $4.5-6.0$ & $-0.06^{+0.04}_{-0.04}$ & $-0.17^{+0.58}_{-0.60}$\tablenotemark{a} & $-0.05^{+0.04}_{-0.04}$ & $0.12^{+0.41}_{-0.36}$\tablenotemark{a} \\
 & $6.0-9.0$ & $-0.07^{+0.13}_{-0.12}$ & \nodata & $-0.09^{+0.14}_{-0.10}$ & \nodata \\
 & $9.0-12.0$ & $-0.09^{+0.33}_{-0.17}$\tablenotemark{a} & \nodata & $-0.26^{+0.39}_{-0.04}$\tablenotemark{a} & \nodata \\
\hline
\multirow{5}{*}{$M_{UV}$} & $2.0-3.0$ & $-0.15^{+0.04}_{-0.06}$ & $-0.59^{+0.18}_{-0.21}$ & $-0.15^{+0.05}_{-0.04}$ & $-0.32^{+0.13}_{-0.16}$ \\
 & $3.0-4.5$ & $-0.10^{+0.05}_{-0.07}$ & $-0.29^{+0.32}_{-0.35}$ & $-0.09^{+0.05}_{-0.06}$ & $-0.24^{+0.50}_{-0.27}$ \\
 & $4.5-6.0$ & $-0.20^{+0.10}_{-0.12}$ & $-0.81^{+1.38}_{-1.11}$\tablenotemark{a} & $-0.19^{+0.11}_{-0.11}$ & $-0.41^{+1.11}_{-0.82}$\tablenotemark{a} \\
 & $6.0-9.0$ & $-0.21^{+0.26}_{-0.20}$ & \nodata & $-0.26^{+0.25}_{-0.18}$ & \nodata \\
 & $9.0-12.0$ & $0.85^{+0.58}_{-0.85}$\tablenotemark{a} & \nodata & $-0.46^{+0.80}_{-0.69}$\tablenotemark{a} & \nodata \\
\enddata
\tablenotetext{a}{At least one of the two samples contains fewer than ten galaxies; these estimates have low statistics.}
\end{deluxetable*}

\section{Clump Formation Mechanisms Signatures} \label{sec:formation}

As discussed in Section~\ref{sec:intro}, stellar clumps are thought to originate through two primary channels: \textit{in-situ} fragmentation via VDI and \textit{ex-situ} accretion via mergers \citep{mandelker2014population}. Because of these fundamentally different formation histories, \textit{in-situ} and \textit{ex-situ} clumps are expected to exhibit distinct properties. \added{In this section, we utilize multiple observational signatures to constrain the relative contributions of different clump formation mechanisms across our sample.}

\subsection{Age Gradients}\label{sec:age}
\begin{figure*}
    \centering
    \includegraphics[width=\linewidth]{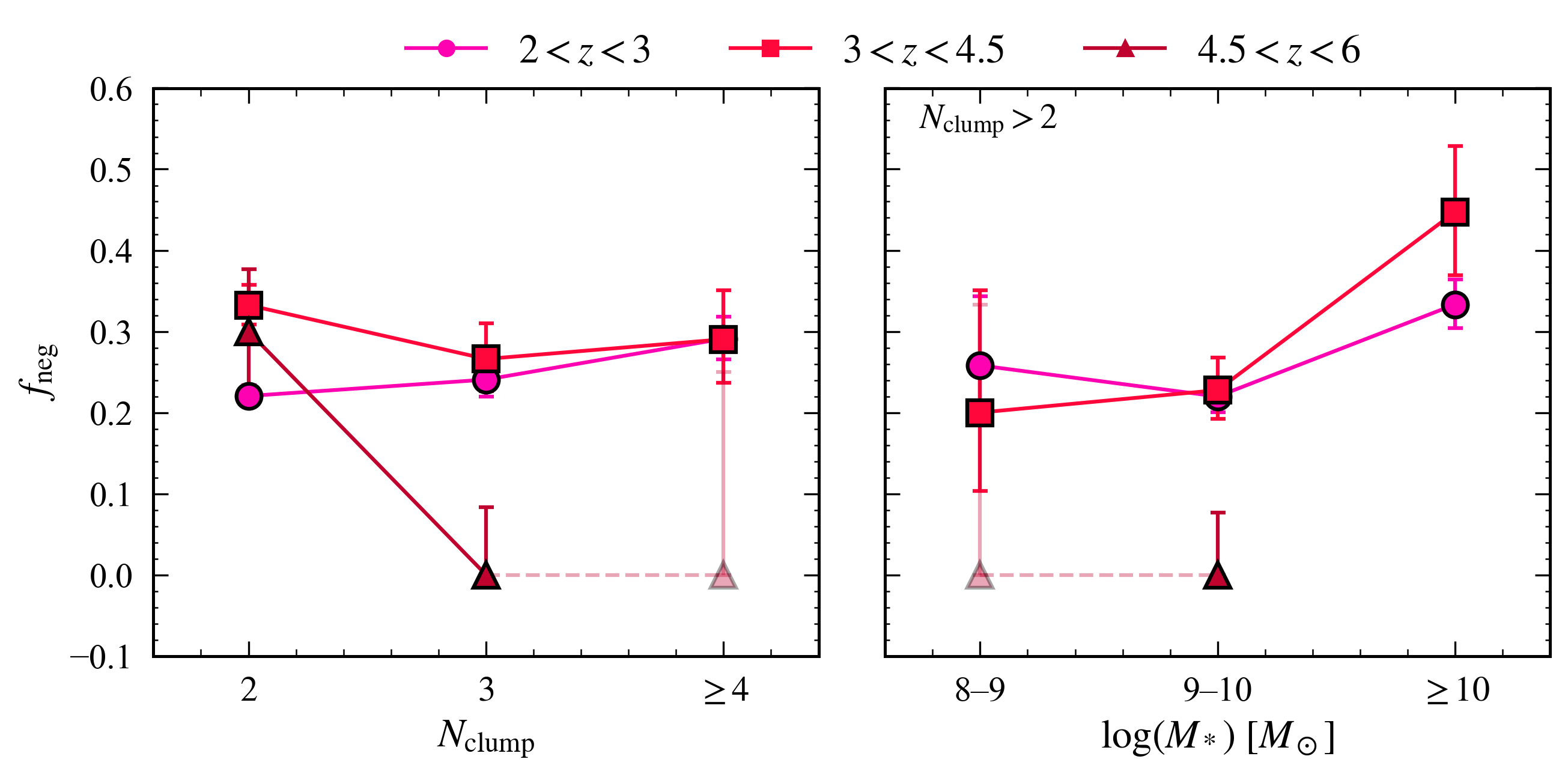}
    \caption{Fraction of galaxies satisfying the negative radial age-gradient criterion, $P(m<0)>0.68$, as a function of clump number (left) and host stellar mass (right). Colors indicate the three redshift bins, $2<z<3$, $3<z<4.5$, and $4.5<z<6$. The stellar mass comparison is restricted to galaxies with $N_\mathrm{clump}>2$. Error bars show 68\% Wilson binomial confidence intervals. Points in bins containing fewer than ten eligible galaxies are shown with reduced opacity, and connecting segments involving these bins are dashed.}
    \label{fig:gradient}
\end{figure*}

Theoretical models \citep[e.g.,][]{noguchi1999clumpy, bournaud2007rapid, dekel2009formation, dekel2022clump, mandelker2014population} predict that \textit{in-situ} clumps migrate inward toward the galactic center due to dynamical friction and gravitational torques. Consequently, they should exhibit a negative radial age gradient, with older clumps at smaller galactocentric radii: outer clumps remain bluer (younger), while inner clumps appear redder (older). Conversely, \textit{ex-situ} clumps formed outside the host galaxy do not follow this systematic aging trend, thereby disrupting the negative gradient. \added{However, whether clumps survive long enough to migrate remains debated, as stellar feedback may disrupt them on timescales shorter than the migration time \citep{genel2012short, hopkins2012stellar, buck2017nihao}.}

Following Section~\ref{clumpsed}, we adopt clump ages as SED-derived stellar mass-weighted ages.

\added{We measure the morphological properties of our galaxies in the rest-frame UV using \textsc{statmorph} \citep{rodriguez2019optical}, with particular emphasis on determining their half-light radii ($R_\mathrm{half}$). For each galaxy, we provide the science image, the corresponding root-mean-square (RMS) uncertainty map, the segmentation map, and the PSF model. All morphological measurements are performed using the default parameter settings, without additional parameter tuning. The segmentation map identifies the target galaxy and distinguishes its emission from neighboring sources during the morphological measurements.}

\added{\textsc{statmorph} provides both parametric morphological measurements based on two-dimensional S\'ersic profile fitting and non-parametric morphological measurements. In particular, we consider three estimates of the half-light radius: $r_{\mathrm{half,~circ}}$, the radius of a circular aperture enclosing 50\% of the galaxy light; $r_{\mathrm{half,~ellip}}$, the semi-major axis of an elliptical aperture enclosing 50\% of the galaxy light; and $r_{\mathrm{half,~Sersic}}$, the effective radius derived from the best-fitting S\'ersic profile. The non-parametric half-light radii are measured relative to the center that minimizes the rotational asymmetry \citep{rodriguez2019optical}.}

\added{To ensure reliable morphological measurements, we restrict our analysis to galaxies with \texttt{flag} = 0, indicating that no problems were identified in the basic morphological measurements. We adopt $r_{\mathrm{half,ellip}}$ as our fiducial galaxy size measurement throughout the subsequent analysis.}

\added{Finally, galactocentric distances $d_\mathrm{clump}$ are measured from the flux-weighted centroid as projected distances and normalized by $r_\mathrm{half,ellip}$ (hereafter $R_\mathrm{half}$).}

\added{We assess evidence for VDI-driven migration by quantifying the radial age gradient of clumps within each individual galaxy using linear fit between clump age and normalized galactocentric distance ($d_\mathrm{clump}/R_\mathrm{half}$)}. To account for uncertainties in the stellar age estimates, we perform 100 Monte Carlo realizations for each galaxy by perturbing the clump ages according to their age uncertainties derived from SED fitting. For each realization, we measure the \added{slope of the linear fit and adopt the median value ($\bar{m}$) as the representative age gradient}. We also compute the fraction of realizations with a negative correlation, $P(m<0)$, which quantifies the probability that a galaxy exhibits a negative age gradient.

\added{We quantify the incidence of negative radial age gradients using $f_\mathrm{neg}$, defined as the fraction of eligible galaxies with $\bar{m}<0$ and $P(m<0)>0.68$. These galaxies exhibit inward-increasing fitted clump ages, consistent with the expected age ordering under the \textit{in-situ} VDI migration scenario. We summarize $f_\mathrm{neg}$ as a function of clump number, $N_\mathrm{clump}$, and host stellar mass in Figure~\ref{fig:gradient}.}

\added{When divided by clump number, the lowest redshift bin, $2<z<3$, shows a modest increase in $f_\mathrm{neg}$, from 0.22 for $N_\mathrm{clump}=2$ to 0.24 for $N_\mathrm{clump}=3$ and 0.29 for $N_\mathrm{clump}\geq4$. However, this ordering is not maintained at $3<z<4.5$, where the corresponding fractions are 0.33, 0.27, and 0.29. At $4.5<z<6$, galaxies with $N_\mathrm{clump}=2$ exhibit a fraction of 0.30, whereas the limited number of galaxies with $N_\mathrm{clump}\geq3$ prevents a firm conclusion. Overall, these measurements indicate that negative radial age gradients occur across different clump numbers, but provide limited evidence for a systematic dependence on $N_\mathrm{clump}$ across the full redshift range.}

\added{The stellar mass comparison, restricted to galaxies with $N_\mathrm{clump}>2$, suggests a higher incidence of negative radial age gradients in massive hosts at $z<4.5$. Galaxies with $\log(M_*/M_\odot)\geq10$ exhibit fractions of approximately 0.33 at $2<z<3$ and 0.45 at $3<z<4.5$, compared with approximately 0.20--0.26 in the lower-mass bins. However, the broad uncertainties in the lowest-mass bin limit our ability to establish a monotonic mass dependence. At $4.5<z<6$, the small sample provides insufficient constraints on the stellar mass dependence.}

\added{Within the VDI migration framework, inward-increasing clump ages are consistent with clumps surviving long enough to migrate toward the galaxy center. However, galaxies that do not satisfy our negative-gradient criterion cannot be directly assigned an \textit{ex-situ} origin. Large uncertainties in the fitted ages, limited radial separation, and short clump lifetimes may weaken or obscure an underlying gradient. Residual contributions from the underlying stellar population may also influence the measured age ordering. Our measurements therefore quantify the incidence of detectable negative age gradients, while the relative contributions of \textit{in-situ} and \textit{ex-situ} clump formation remain uncertain.}

\added{The suggested enhancement of $f_\mathrm{neg}$ in massive hosts may be related to differences in their dynamical properties. Observational studies at $z\sim2$ find that more massive star-forming galaxies generally exhibit greater rotational support, as quantified by $V_\mathrm{rot}/\sigma$, while lower-mass systems more frequently have dispersion-supported kinematics \citep{simons2016kinematic, wisnioski2019kmos}. A similar stellar mass dependence is found for gaseous disks in the TNG50 simulation \citep{pillepich2019first}. The analytic framework of \citet{orr2024cookie} additionally connects $N_\mathrm{clump}$ to disk properties. Together, these studies motivate the possibility that the trends with stellar mass and clump number reflect related aspects of the host galaxy's dynamical state.}

\added{Such a connection would be compatible with \textit{in-situ} clump formation and subsequent evolution within the host disk. However, our measurements do not establish whether stellar mass or $N_\mathrm{clump}$ independently governs the incidence of negative age gradients. Differences in clump number, radial sampling, and the precision of the fitted ages may also contribute to the apparent mass dependence.}

\added{If the measured gradients reflect inward migration, the associated transport of stellar mass could contribute to central galaxy growth, providing a possible connection to studies of bulge assembly \citep{tadaki2014nature, ji2024buildup, zhu2026clumps}. Establishing this connection for our sample requires additional constraints on clump survival, dynamics, and the spatial distribution of stellar mass.}

\subsection{\added{Clump-to-Host Stellar Mass Ratio}} \label{sec:massratio}
\begin{figure*}
    \centering
    \includegraphics[width=\linewidth]{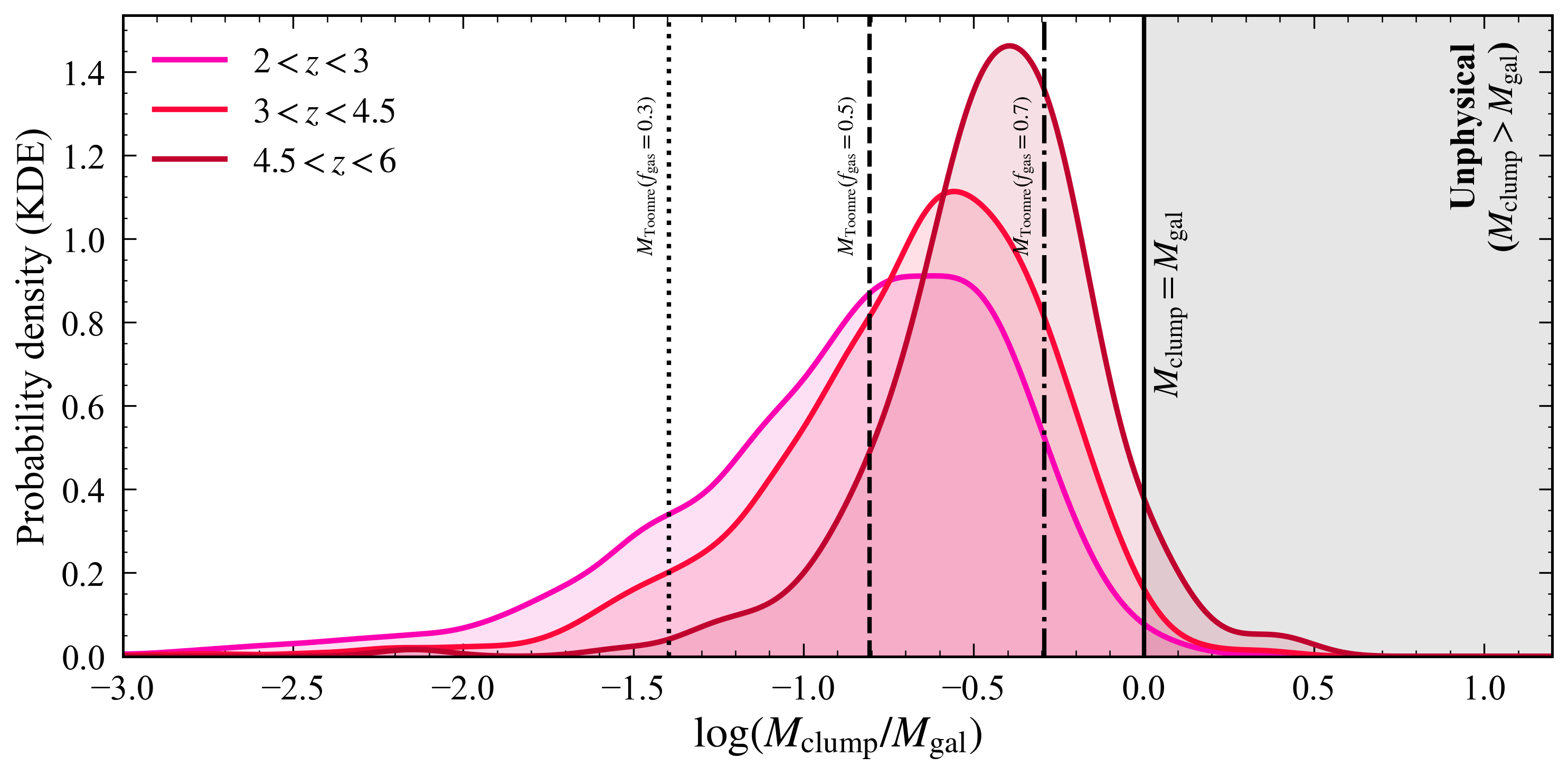}
    \caption{Distributions of the clump-to-host stellar mass ratio in three redshift bins, $2\leq z<3$, $3\leq z<4.5$, and $4.5\leq z<6$, shown as kernel density estimates. The vertical dotted, dashed, and dash-dotted lines mark the predicted Toomre clump-to-host stellar mass ratios for $f_\mathrm{gas}=0.3$, 0.5, and 0.7, respectively. The solid vertical line marks $M_\mathrm{clump}=M_\mathrm{gal}$, and the gray region indicates fitted clump masses exceeding their host stellar masses.}
    \label{fig:toomre}
\end{figure*}
Using the individual clump properties derived in the previous section, we compare the stellar mass of each clump with their host galaxy. The clump-to-host stellar mass ratio provides additional context for investigating clump origins. \textit{Ex-situ} components can populate the massive end of the clump distribution \citep{mandelker2014population}. For example, \citet{zanella2019clumps} find typical stellar mass ratios of approximately 1:5 for components interpreted as accreting satellites, spanning approximately 1:10--1:1. However, a mass ratio above 0.1 does not uniquely identify an \textit{ex-situ} origin, nor does a lower ratio exclude this possibility.

We follow the approach described in Section 3.3 of \citet{ji2024buildup} by comparing the clump-to-host stellar mass ratio with the Toomre mass, defined as the maximum mass of clumps to form from Toomre instability \citep{toomre1964gravitational}. We adopt
\begin{equation}
    M_\mathrm{Toomre} \approx 5\times10^9 \left(\frac{f_\mathrm{young}}{0.4}\right)^2 \left(\frac{M_\mathrm{disk}}{10^{11} M_\odot}\right) M_\odot,
\end{equation}
where $f_\mathrm{young}$ is the mass fraction of the young, star-forming component and $M_\mathrm{disk}$ is the total disk mass. As in \citet{ji2024buildup}, we approximate $f_\mathrm{young}\approx f_\mathrm{gas}$, where $f_\mathrm{gas}=M_\mathrm{gas}/(M_\mathrm{gas}+M_*)$. Because our SED fitting measures stellar mass rather than baryonic disk mass, we estimate $M_\mathrm{disk}=M_*/(1-f_\mathrm{gas})$, assuming that the integrated host stellar mass represents the disk stellar mass. The predicted threshold relative to the host stellar mass is therefore
\begin{equation}
    \frac{M_\mathrm{Toomre}}{M_*} \approx \frac{0.05}{1-f_\mathrm{gas}} \left(\frac{f_\mathrm{gas}}{0.4}\right)^2.
\end{equation}

As we do not have direct measurements of gas mass, we adopt $f_\mathrm{gas}=0.5$ as a fiducial assumption and consider 0.3 and 0.7 to illustrate the sensitivity to the unknown gas content. These values correspond to $M_\mathrm{Toomre}/M_*\approx0.04$, 0.16, and 0.51 for $f_\mathrm{gas}=0.3$, 0.5, and 0.7, respectively. Figure~\ref{fig:toomre} shows the distributions of the clump-to-host stellar mass ratios. We also report the fraction of galaxies containing at least one clump exceeding each Toomre threshold in Table~\ref{tab:toomre_galaxy_fraction}.

\begin{deluxetable}{ccccc}
\tablecaption{Fraction of clumpy galaxies hosting at least one clump above the adopted Toomre mass ratio.\label{tab:toomre_galaxy_fraction}}
\tablehead{\colhead{Redshift} & \colhead{$N_{\rm gal}$} & \colhead{$f_{\rm gas}=0.3$} & \colhead{$f_{\rm gas}=0.5$} & \colhead{$f_{\rm gas}=0.7$}}
\startdata
$2.0-3.0$ & 4040 & 94.0\% & 68.8\% & 11.2\% \\
$3.0-4.5$ & 1732 & 96.7\% & 78.5\% & 18.8\% \\
$4.5-6.0$ & 200 & 99.5\% & 89.5\% & 33.0\% \\
\enddata
\end{deluxetable}

Clumps with clump-to-host stellar mass ratios above the Toomre threshold may be attributed to growth or coalescence, unresolved blends, or a possible \textit{ex-situ} origin. For each fixed $f_\mathrm{gas}$ considered, we find a persistent redshift trend, with higher redshifts corresponding to higher fractions of galaxies containing such clumps. This trend could reflect one or more of the possibilities mentioned above. If it arises solely from differences in clump origins, our findings would suggest an evolution from predominantly \textit{ex-situ} to predominantly \textit{in-situ} clump formation toward lower redshift.

However, we should also consider contributions from the underlying host stellar population and uncertainties in the SED-derived masses, which can affect the inferred ratios. Conversely, clumps below the threshold are compatible with \textit{in-situ} fragmentation but are not necessarily formed through this mechanism. The use of the integrated host stellar mass as a proxy for the disk stellar mass introduces an additional uncertainty in galaxies with substantial central stellar components.

\subsection{Merger Rate}
\begin{figure*}
    \centering
    \includegraphics[width=\linewidth]{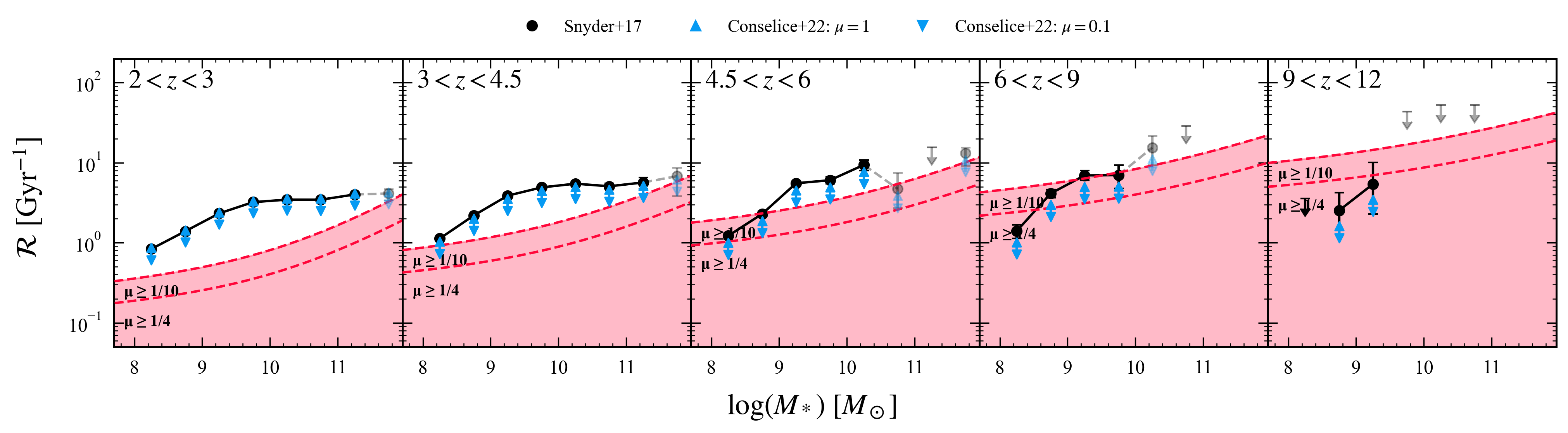}
    \caption{Implied merger rates required to account for the observed clumpy galaxy fractions under the merger-only hypothesis, as a function of stellar mass. Black circles represent merger rate measured with \cite{synder2017massive} merger timescale. The blue arrows show the range of inferred merger rates obtained with the timescale of \cite{conselice2022direct} over $\mu=0.1-1$. \textit{Dashed lines}: cumulative merger rates from \citet{rodriguez2015merger} for two merger mass ratios: $\geq 1/10$ (minor + major) and $\geq 1/4$ (major only). \textit{Shaded red region}: The range between the predicted cumulative major-merger and major-plus-minor-merger rates, i.e., where the clumpy galaxy population can be explained by merger events alone. }
    \label{fig:merger}
\end{figure*}
To further test the merger scenario, we investigate whether the clumpy galaxy population can be explained entirely by expected galaxy merger rates. Under a test hypothesis that all clumps originate exclusively from mergers, we calculate the implied merger rate by:
\begin{equation}
    \mathcal{R} \equiv \frac{dN_{\rm merger}}{dt} = \frac{f_{\rm int}}{\tau},
\end{equation}
where $\tau$ is the typical merger timescale. Following the test hypothesis, we assumed all clumpy features arise from galaxy–galaxy interactions, which leads to $f_{\rm int} = f_{\rm clumpy}$.

\added{However, this calculation depends strongly on the adopted merger timescale, as demonstrated by \citet{romano2021alpine}. We therefore consider two prescriptions. The first is the redshift-dependent timescale calibrated using the Illustris simulation by \citet{synder2017massive}, expressed as $\tau = 2.4(1+z)^{-2}\ \text{Gyr}$. The second prescription is the redshift- and mass-ratio-dependent merger timescale presented by \citet{conselice2022direct}, calibrated using IllustrisTNG300-1 and applied to observed galaxy pairs in the REFINE survey, expressed as $\tau = a(1+z)^b\ \text{Gyr}$, where
\begin{align*}
    a &= (-0.65 \pm 0.08)\,\mu + (2.06 \pm 0.01), \\
    b &= -1.60 \pm 0.01,
\end{align*}
and $\mu$ is the secondary-to-primary stellar mass ratio. For this comparison, we do not assign a representative mass ratio to our galaxies. Instead, we show the range of inferred merger rates obtained by varying $\mu$ from 0.1 to 1 in the prescription of \citet{conselice2022direct}. Over most of our redshift range, this prescription yields longer timescales and consequently lower inferred merger rates than that of \citet{synder2017massive}. These calculations illustrate the sensitivity of the inferred rates to the adopted timescale, with the Snyder prescription generally defining the upper envelope among the prescriptions considered. The resulting range represents variation between the adopted prescriptions and mass ratios, rather than physical upper and lower limits or a statistical confidence interval.}

Figure~\ref{fig:merger} compares our derived rates to the cumulative merger rates from the Illustris simulation \citep[Table 1 from][]{rodriguez2015merger}. Merger rates are shown for mass ratios spanning minor ($\mu \geq 1/10$) to major ($\mu \geq 1/4$) mergers across five redshift bins. Following Figure~\ref{fig:merger} and our test hypothesis, the clumpy galaxy population can be entirely explained by merger processes if the data points fall within the allowed merger region marked in red shade. If the implied merger rates located above the predicted rates for major and minor mergers, the merger-only test hypothesis is rejected, as it is insufficient under the adopted timescale and mass-ratio assumption.  This may indicate an additional contribution from other clump formation processes, including \textit{in-situ} disk fragmentation.

\added{At $2<z<3$, the inferred rates required to account for the clumpy galaxy population generally exceed the predicted major-plus-minor merger rates, although the most massive bins may be consistent with this prediction within the adopted timescale range. At $3<z<4.5$, lower-mass galaxies ($\log(M_*/M_\odot)<8.5$) exhibit rates marginally consistent with the merger predictions. At $4.5<z<6$, the comparison suggests a stellar mass dependence: the inferred rates for lower-mass clumpy galaxies ($\log(M_*/M_\odot)\leq9$) are consistent with the predicted merger rates, whereas those of more massive galaxies suggest that an additional contribution may be required. At $z>6$, the inferred rates for most bins are compatible with the predicted major or major-plus-minor merger rates.}

\added{These comparisons suggest that mergers are numerically capable of accounting for a larger fraction of the clumpy galaxy population at high redshift under the adopted timescale prescriptions. However, this agreement does not establish that mergers dominate clump formation or identify a distinct transition epoch between formation mechanisms. Toward cosmic noon, the excess of the inferred rates over the merger predictions suggests that additional processes, potentially including \textit{in-situ} VDI, contribute to the observed clumpy population. The apparent stellar mass dependence further suggests that this additional contribution may be more important in massive hosts at lower redshift. These interpretations remain sensitive to the adopted merger timescales and theoretical merger-rate predictions, as well as the assumption that galaxy-pair observability timescales adequately describe the visibility of merger-induced clumpy structures.}

\added{Our results can be considered alongside previous studies suggesting an evolving contribution from different clump formation mechanisms. \citet{nakazato2024merger} use the FirstLight simulation to investigate the origins of clumpy structures detectable with JWST and find an important contribution from mergers. Observationally, \cite{harikane25uvlf} identify clumpy morphologies and starburst star formation histories in galaxies at $z>7$, which they interpret as suggestive of merger activity.}

At intermediate redshifts, $z\sim2-5$, previous studies \added{suggest that both \textit{in-situ} formation and mergers contribute to the clump population}. \citet{ribeiro2017vimos} present an observational study of clumpy galaxies using HST-ACS imaging over $2\lesssim z\lesssim6$. They interpret their results as evidence for two coexisting modes of clump formation based on clump luminosity: low-luminosity clumps are consistent with \textit{in-situ} disk fragmentation via VDI, possibly with a minor merger contribution, while the dominant population of two-clump galaxies hosts clumps that are too massive to form via VDI and instead have properties resembling those of merging pairs at similar redshifts, suggesting a major merger origin. More recently, \citet{sok2025stellar} arrive at a broadly consistent picture through the clump stellar mass function (cSMF). They find that the combined cSMF follows a power-law slope of $\alpha\approx-2$, consistent with \textit{in-situ}-dominated clump formation \citep{dessauges2018first}. However, when split by host stellar mass, massive galaxies ($\log(M_*/M_\odot)>10$) exhibit a significantly flatter slope than intermediate-mass galaxies ($8.5\leq\log(M_*/M_\odot)<10$), tentatively suggesting an additional contribution from \textit{ex-situ}, merger-driven formation in the most massive systems. \added{This finding highlights a possible stellar mass dependence in clump formation, although it is not directly equivalent to our comparison in Figure~\ref{fig:merger}, which tests whether mergers are numerically sufficient to account for the clumpy galaxy population.}

At lower redshifts, particularly around cosmic noon ($z\lesssim2$), observational studies \added{provide evidence consistent with an important contribution from} the VDI scenario. A common line of evidence comes from comparing the observed clumpy fraction \citep{guo2015clumpy, shibuya2016clumpy, sattari2023fraction, de2025fraction, mercier2026clumpiness} with the clumpy fraction predicted by VDI-based simulations, finding broad agreement. \added{If VDI-driven clump formation is sustained by the accretion of metal-poor gas}, one would expect clumpy galaxies to exhibit lower gas-phase metallicities than their non-clumpy counterparts. \citet{sok2025indication} test this prediction through a metallicity analysis, finding that clumpy galaxies indeed show a systematic offset toward lower metallicities relative to non-clumpy galaxies, consistent with ongoing cold gas accretion \added{supporting} \textit{in-situ} clump formation.

\added{Our merger-rate comparison suggests that the relative contribution of mergers to the observed clumpy galaxy population may evolve with redshift. Under the adopted timescale prescriptions, mergers are numerically capable of accounting for a larger fraction of clumpy galaxies at high redshift, whereas additional formation processes may be required toward cosmic noon. This interpretation is broadly consistent with the redshift evolution of the clump-to-host stellar mass ratios discussed in Section~\ref{sec:massratio}, although neither diagnostic uniquely establishes the dominant clump formation mechanism.}

\subsection{Environments}
\begin{figure*}
    \centering
    \includegraphics[width=\linewidth]{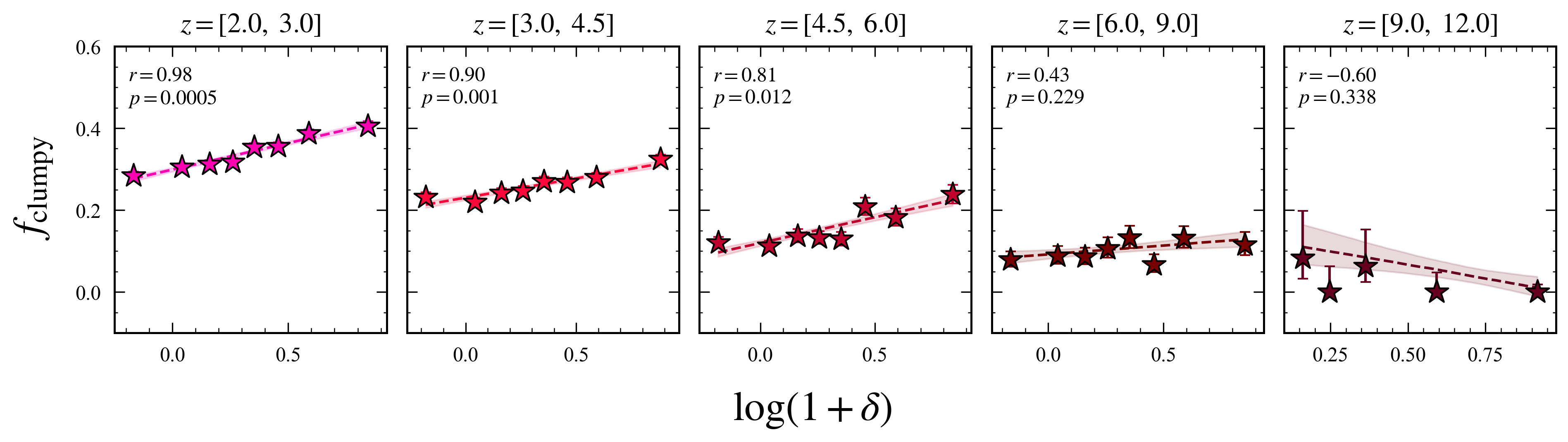}
    \caption{Clumpy fraction as a function of galaxy overdensity factor, divided in five redshift bins. We show the best fit line and their uncertainty with solid line and transparent region. On each panel, we also show the results of the Spearman rank correlation coefficient ($r$) and their $p$-value.}  
    \label{fig:delta}
\end{figure*}

The nature of clump formation in high-redshift galaxies is also expected to depend on the large-scale environment in which the host galaxy resides. This environmental dependence arises through two distinct scenarios. First, \textit{in-situ} clump formation via VDI requires a sustained supply of fresh cold gas, which is regulated by the galaxy's position within the cosmic web, particularly its proximity to cold gas filaments that feed star-forming disks. This picture is supported by findings that star formation activity is significantly correlated with local galaxy environment \citep{chartab2020large, taamoli2024cosmos2020, shi2024nature, hatamnia2025large}. Second, \textit{ex-situ} clumps originating from minor mergers and tidal accretion are expected to be more frequent in denser environments, where the higher number density of neighboring galaxies increases the probability of gravitational interactions \citep{shibuya2025galaxy}. 

Motivated by this expectation, we investigate whether clumpy galaxies preferentially reside in higher-density environments. We quantify the local environment by computing the surface number density of galaxies following \citet{sutanto2026beacon}, incorporating both positional information and photometric redshift PDFs into a kernel density estimation (KDE) framework \citep{chartab2020large}. The surface density is evaluated on individual redshift slices, from which we derive an overdensity parameter for each galaxy defined as $\delta = \Sigma/\bar{\Sigma} - 1$, where $\sigma$ is the local surface density at the galaxy's position and $\bar{\sigma}$ is the mean surface density within the corresponding redshift slice. We show our result in Figure~\ref{fig:delta}.

To assess the association between clumpy fraction and local overdensity, we compute Spearman’s rank correlation coefficient in each redshift bin. We propagate uncertainties in the clumpy fraction through Monte Carlo realizations. We show the result of the correlation coefficients and their statistical significance in Figure~\ref{fig:delta}.

In our results, the clumpy fraction \added{ exhibits a significant positive correlation with local overdensity at $2<z<6$. This differs from \citet{sattari2023fraction}, who found no significant environmental dependence at $z\lesssim3$. Meanwhile, \citet{adams2025prevalence} found an environmental correlation in their local star-forming sample, but little or no relationship after controlling for sSFR or color. We note that the clumpy fractions presented here are not restricted to galaxies with comparable stellar masses or star formation rates. Therefore, the observed trends may partly reflect differences in host galaxy properties across environments, rather than an independent environmental dependence.}

\added{To examine whether the environmental association persists after accounting for host galaxy properties, we adopt a multivariate approach following \citet{morishita2017glass}. Because our outcome is a binary classification (clumpy or non-clumpy), we use logistic regression to model the probability that galaxy $i$ is classified as clumpy:
\begin{equation}
    p_i \equiv P(y_i=1)
    = \frac{1}{1+\exp(-\eta_i)},
\end{equation}
where $y_i=1$ denotes a clumpy galaxy and $y_i=0$ denotes a non-clumpy galaxy. The linear predictor is
\begin{align}
    \eta_i &= \alpha \nonumber \\
    &+ \beta_\delta \log_{10}\left(\frac{1+\delta_i}{1+\delta_0}\right) \nonumber\\
    &+ \beta_M \log_{10}\left(\frac{M_{*,i}}{M_{*,0}}\right) \nonumber \\
    &+ \beta_s \log_{10}\left(\frac{\mathrm{sSFR}_i}{\mathrm{sSFR}_0}\right)\nonumber \\
    &+ \beta_z(z_i-z_0).
\end{align}
The linear predictor is normalized to its median value ($\delta_0$, $M_{*,0}$, $\mathrm{sSFR_0}$, and $z_0$) calculated on each redshift bin. We estimate the regression coefficients in each redshift bin by maximizing the likelihood with the observed clumpy and non-clumpy classifications. We present our results in Table~\ref{tab:environment_logit}, along with their 95\% confidence intervals. We leave out the calculation at $9<z<12$ as the number of clumpy galaxy is insufficient. }

\begin{deluxetable*}{ccccccc}
\tablecaption{Logistic regression coefficients for observed galaxy clumpiness\label{tab:environment_logit}}
\tablehead{\colhead{Redshift} & \colhead{$N_{\rm gal}$} & \colhead{$\alpha$} & \colhead{$\beta_\delta$} & \colhead{$\beta_M$} & \colhead{$\beta_z$} & \colhead{$\beta_s$}}
\startdata
$2.0-3.0$ & 17466 & $-0.86^{+0.04}_{-0.04}$ & $0.63^{+0.12}_{-0.12}$ & $1.50^{+0.06}_{-0.06}$ & $-0.22^{+0.13}_{-0.13}$ & $0.46^{+0.05}_{-0.05}$ \\
$3.0-4.5$ & 11675 & $-1.25^{+0.05}_{-0.05}$ & $0.54^{+0.13}_{-0.13}$ & $1.41^{+0.09}_{-0.09}$ & $-0.39^{+0.12}_{-0.12}$ & $0.24^{+0.07}_{-0.07}$ \\
$4.5-6.0$ & 3630 & $-2.11^{+0.12}_{-0.12}$ & $0.77^{+0.30}_{-0.30}$ & $1.64^{+0.20}_{-0.20}$ & $-0.18^{+0.25}_{-0.25}$ & $0.58^{+0.24}_{-0.24}$ \\
$6.0-9.0$ & 1324 & $-2.40^{+0.21}_{-0.21}$ & $0.29^{+0.59}_{-0.59}$ & $1.53^{+0.44}_{-0.44}$ & $-0.42^{+0.32}_{-0.32}$ & $0.41^{+0.57}_{-0.57}$ \\
$9.0-12$ & 134 & \nodata & \nodata & \nodata & \nodata & \nodata \\
\enddata
\end{deluxetable*}

\added{Across the redshift bins, the stellar mass coefficient is consistently positive and the largest, with $\beta_M\approx1.5$. By fixing other properties, a one-dex increase in stellar mass corresponds to a factor of $\exp(\beta_M)\approx4.5$ increase in the odds of a galaxy being classified as clumpy. The local overdensity coefficient is also positive but smaller, ranging from 0.29 to 0.77. For example, at $z=2.0-3.0$, even a one-dex increase in $\log(1+\delta)$ corresponds to a factor of $\exp(\beta_\delta)\approx1.9$ increase in these odds. The stronger correlation with stellar mass is consistent with our findings in Section~\ref{sec:properties}. Nevertheless, the estimated overdensity coefficients and their 95\% confidence intervals lie above zero at least up to $z<6$, indicating that a positive association with local overdensity remains, even after accounting secondary factor, i.e., stellar mass, sSFR, and redshift. }

\added{We caution, however, that photometric redshift uncertainties may blur genuine environmental signals, particularly at $z \gtrsim 3$ where photo-$z$ precision degrades. Furthermore, our projected overdensity metric may not fully capture the true three-dimensional environment of individual galaxies. The fitted association should therefore be interpreted in terms of the projected environment measured here.}

\section{Summary and Conclusions} \label{sec:conclusion}

In this study, we have utilized multi-band JWST/NIRCam imaging across $\sim800$ arcmin$^2$ of five legacy fields (CEERS, GOODS-North, GOODS-South, PRIMER-UDS, and PRIMER-COSMOS) to investigate the demographics and formation mechanisms of clumpy galaxies at $2 < z < 12$. We model the smooth component of each galaxy using a starlet wavelet transform, and run our clump-detection algorithm on the residual image to isolate sub-kiloparsec star-forming clumps from the underlying disk. In total, we identify \nclumpy clumpy galaxies out of a parent sample of \ntotal galaxies spanning this redshift range. Our primary findings are summarized as follows:

\begin{enumerate}
    \item \textit{Clumpy fraction--redshift}. The fraction of clumpy galaxies peaks at $\sim55\%$ during cosmic noon ($z\approx2$--$3$) and declines toward earlier epochs, reaching $\sim5\%$ at $9<z<12$.
    
    \item \textit{Clumpy fraction--stellar mass}. The clumpy fraction generally increases with stellar mass. At $2<z<3$, this trend persists when we adopt a fixed minimum clump-to-host fractional luminosity across all stellar masses. At $z<4.5$, the increase is less pronounced at the massive end ($\log(M_*/M_\odot)\geq10$).
    
    \item \textit{Host galaxy properties}. Clumpy galaxies generally have higher stellar masses and SFRs, broader dust attenuation distributions, and brighter UV magnitudes. After matching in stellar mass and redshift, low-clump galaxies have SFRs and sSFRs similar to those of their non-clumpy controls, while high-clump galaxies show larger positive offsets in the redshift bins where the comparison is well constrained.
    
    \item \textit{Negative radial age gradients}. We find limited evidence for a systematic dependence of $f_\mathrm{neg}$ on clump number. However, among galaxies with $N_\mathrm{clump}>2$, $f_\mathrm{neg}$ is tentatively higher in more massive hosts at $z<4.5$.
    
    \item \textit{Clump-to-host mass ratios}. For all adopted values of $f_\mathrm{gas}$, the fraction of hosts with at least one clump whose SED-derived stellar mass exceeds the Toomre threshold decreases toward lower redshift. The measured mass ratios are therefore more compatible with \textit{in-situ} fragmentation under the adopted Toomre model at lower redshift.
    
    \item \textit{Merger rates}. Under the adopted merger timescale prescriptions, predicted merger rates can account for a larger share of the clumpy galaxy population at $z>6$. Toward cosmic noon, the rates required to explain the observed clumpy fractions exceed the merger predictions in several stellar-mass bins, suggesting a contribution from additional processes such as \textit{in-situ} clump formation.
    
    \item \textit{Environment}. The clumpy fraction increases with local projected overdensity up to $z\lesssim6$. The estimated overdensity coefficient remains positive after accounting for stellar mass, sSFR, and redshift, and the fitted association is stronger for stellar mass.
\end{enumerate}

Our study suggests that the formation of star-forming clumps may evolve across cosmic time and depend on host stellar mass. At early epochs ($z\gtrsim6$), our findings are consistent with a larger contribution from \textit{ex-situ} clump formation. Moving toward lower redshift ($z<4.5$), \textit{in-situ} formation through violent disk instability may become more important as we approach the peak of the clumpy fraction at $z=2-3$, near the peak of the cosmic star-formation rate density. The higher incidence of negative radial age gradients in massive hosts and the excess over predicted merger rates in some high-mass bins suggest that this shift may begin at higher redshift in more massive galaxies, although its timing remains uncertain. Where the observed age gradients reflect inward clump migration, this process could contribute to the buildup of central galactic bulges. The number of clumps may also provide clues to their formation, although our measurements show limited evidence for a systematic dependence on clump number.

Future spectroscopic follow-up with JWST/NIRSpec and ALMA will be essential to kinematically confirm the \textit{in-situ} and \textit{ex-situ} nature of individual clumps and to precisely map their gas-phase metallicities, while spatially resolved photometric analyses will further characterize clump properties across a statistically meaningful sample.

%

\section{Software and third party data repository citations} \label{sec:cite}
\textsc{astropy} \citep{astropy2013, astropy2018, astropy2022}, \textsc{CIGALE} \citep{boquien2019cigale}, \textsc{DJA-SEpp} \citep{genin2025dawn}, \textsc{eazy-py} \citep{brammer2008eazy}, \textsc{grizli} \citep{brammer2023grizli}, \textsc{piXedfit} \citep{abdurrouf2021pixedfit}, \textsc{photutils} \citep{bradley2025astropy}, \textsc{pypher} \citep{boucaud2016}, \textsc{PSFEx} \citep{bertin2011automated}, \textsc{scarlet} \citep{melchior2018scarlet}, \textsc{sep} \citep{barbary2016sep}, \textsc{SExtractor} \citep{bertin1996sextractor}, \textsc{statmorph} \citep{rodriguez2019optical}

\begin{acknowledgments}
All of the data presented in this paper were obtained from the Mikulski Archive for Space Telescopes (MAST) at the Space Telescope Science Institute. The specific observations analyzed can be accessed via doi \dataset[10.17909/yf3f-1263]{https://doi.org/10.17909/yf3f-1263}. The data products presented herein were retrieved from the Dawn JWST Archive (DJA). DJA is an initiative of the Cosmic Dawn Center (DAWN), which is funded by the Danish National Research Foundation under grant DNRF140. The kernel density estimation calculations were carried out on the Multi-wavelength Data Analysis System operated by the Astronomy Data Center (ADC), National Astronomical Observatory of Japan. RAS and NSH acknowledge financial support from the Japanese Government (Ministry of Education, Culture, Sports, Science and Technology; MEXT). We gratefully acknowledge the funding from the ITB research grant under the Research and Innovation Program (PPMI) FMIPA ITB 2026. IKF acknowledges support from JSPS grant 24K22908. We acknowledges the use of ChatGPT and Claude for language refinement, coding assistance, literature exploration, and editorial review, with all AI-assisted contributions subject to the author's supervision, verification, and responsibility. 
\end{acknowledgments}





%
\facilities{Hubble Space Telescope (HST), James Webb Space Telescope (JWST)}


\bibliography{sample702}{}
\bibliographystyle{aasjournalv7.1}



\end{document}